\RequirePackage{fix-cm}
\documentclass[11pt]{article}

\usepackage{graphicx,amsmath,amsthm,amssymb,enumitem}
\numberwithin{equation}{section}
\usepackage[numbers,sort&compress]{natbib}
\usepackage{lmodern,microtype}
\usepackage[fontsize=11.45pt]{scrextend}
\usepackage{setspace}
\usepackage[paper=a4paper,top=3.1cm,bottom=3.1cm,right=2.4cm,left=2.4cm]{geometry}
\usepackage{hyperref}
\hypersetup{pdfstartview=FitV,hidelinks}
\renewcommand{\title}[1]{\vbox{\center\bfseries\Large #1}\vspace{5mm}}
\renewcommand{\author}[1]{\vbox{\center#1}\vspace{5mm}}
\newcommand{\address}[1]{\vbox{\center\itshape #1}}
\newenvironment{acknowledgments}{\subsection*{Acknowledgements}}{}
\usepackage{booktabs,array,placeins}

\newcommand{\GB}{\mathcal{G}}
\newcommand{\MP}{M_P}
\newcommand{\Om}{\Omega_{\rm GW}}
\newcommand{\Pz}{\mathcal{P}_\zeta}
\newcommand{\PT}{\mathcal{P}_T}
\newcommand{\eb}{\epsilon_{\rm bg}}
\newcommand{\emx}{\epsilon_{\max}}
\newcommand{\sech}{\mathop{\rm sech}\nolimits}

\hypersetup{pdftitle={Gravitational-Wave Echoes of a Hubble Drop during Inflation},pdfauthor={Huilong Tian and Anna Tokareva},pdfsubject={Inflation and gravitational waves},pdfkeywords={effective field theories, early universe, inflation, gravitational waves},bookmarksnumbered=true}

\newcommand{\PaperAbstract}{%
How much can gravitational waves reveal about the expansion history of the inflationary Universe? We show that a rapid drop in the Hubble rate can produce a potentially observable gravitational-wave background through the amplification of scalar perturbations. We develop an analytical description of this mechanism and determine the largest signals compatible with perturbative control and causality. For a CMB-normalised initial spectrum, our consistency conditions limit the curvature power spectrum to approximately $10^{-3}$ in the absence of higher-derivative corrections, while leaving gravitational-wave signals within the projected reach of future detectors. We further establish when the expansion history alone determines the signal in multifield inflation. In two explicit models, the single-field prediction reproduces the induced peak to within 0.06\% in one case and underestimates it by more than thirteen orders of magnitude in the other.}

\begin{document}
  \hypersetup{pageanchor=false}
  \begin{titlepage}
  \begin{center}
    \hfill \\
    \vskip 0.5cm
    \title{Gravitational-Wave Echoes\\[5pt]of a Hubble Drop during Inflation}
    \author{\large Huilong Tian$^{a,b,c\,\ddagger}$, Anna Tokareva$^{a,d,e\,\dagger}$}
    \address{$^a$School of Fundamental Physics and Mathematical Sciences, \\
      Hangzhou Institute for Advanced Study, UCAS, Hangzhou 310024, China\\[1.5mm]
      $^b$Institute of Theoretical Physics, Chinese Academy of Sciences, Beijing 100190, China\\[1.5mm]
      $^c$University of Chinese Academy of Sciences, Beijing 100049, China\\[1.5mm]
      $^d$Department of Physics, Blackett Laboratory, Imperial College London, SW7 2AZ London, UK\\
      $^e$International Centre for Theoretical Physics Asia-Pacific, Beijing/Hangzhou, China\\[1.5mm]}
    \vspace{.3cm}
  \end{center}
  \vspace{0.15cm}
  \begin{abstract}
    \PaperAbstract
  \end{abstract}
  \vfill
  \noindent\rule{6.5cm}{0.4pt}\\
  $\,^\dagger$ \href{mailto:tokareva@ucas.ac.cn}{tokareva@ucas.ac.cn}\\
  $\,^\ddagger$ \href{mailto:tianhuilong24@mails.ucas.ac.cn}{tianhuilong24@mails.ucas.ac.cn}
  \end{titlepage}
  \hypersetup{pageanchor=true}
  \tableofcontents
  \baselineskip=17.63pt
  \newpage

\section{Introduction}\label{sec:intro}
The cosmic microwave background (CMB) and large-scale structure probe only about seven of the last sixty e-folds of inflation.
During the remaining e-folds, cosmic expansion need not remain smooth: a phase transition in a sector coupled to the inflaton~\cite{An:2020fff,Lesgourgues:Transition,Hu:GUT,Zou:Transition}, a turn of the trajectory in a multi-field potential~\cite{Silk:1986vc,Achucarro:2010da,Palma:SharpTurn,Fumagalli:Turning,Dalianis:TwoStage}, or a localised feature in the potential~\cite{Starobinsky:1992ts,Kefala:2020xsx,Inomata:2021uqj,Adams:Step} can change the Hubble rate on a time scale shorter than a Hubble time.
A sharp feature can amplify small-scale curvature perturbations~\cite{Byrnes:2018txb,Inomata:Step,Cole:Transitions,Carrilho:Growth,Tasinato:Growth}, which can form primordial black holes (PBHs)~\cite{Carr:2020gox} and source second-order gravitational waves~\cite{Ananda:2006af,Baumann:2007zm,Kohri:2018awv,Domenech:2021ztg,Fumagalli:2020nvq} in the frequency bands of planned detectors~\cite{Bartolo:LISA}, while simultaneously modifying the spectrum of primary gravitons~\cite{Starobinsky:1979ty,Pi:2019ihn}.

For example, symmetry breaking in a field coupled to the inflaton can abruptly change the inflaton mass~\cite{Adams:Multiple,Hunt:Multiple,Joy:Transition}.
In hybrid inflation, fluctuations of the waterfall field can produce a narrow peak in the curvature spectrum~\cite{Abolhasani:Spikes} and, in some models, lead to PBH formation~\cite{GarciaBellido:Hybrid,Clesse:Hybrid,Braglia:Hybrid}.
A first-order transition during inflation can source gravitational waves directly through bubble collisions~\cite{Chialva:Inflation,An:FirstOrder} and indirectly through the curvature perturbations it generates~\cite{An:Induced}.

Rather than committing to a specific inflaton potential, we parametrise the feature directly through the Hubble rate.
Whenever a single scalar degree of freedom carries $\rho+p$, the sum of the energy density and pressure, as in single-field inflation or multi-field models whose orthogonal fields remain heavy and unexcited, the background is fixed entirely by $H(t)$.
A sharp feature is then modelled as a rapid drop from $H_0$ to $H_1$,
\begin{equation}\label{e:1.1}
 H(t)=\frac{H_0+H_1}{2}-\frac{\Delta H}{2}\tanh(bt),\qquad \Delta H=H_0-H_1,
\end{equation}
characterised by its depth $\Delta H$ and transition rate $b>H_0$.
Equation~\eqref{e:1.1} isolates the rapid transition itself; we include the slow-roll drift away from the feature in section~\ref{sec:setup}.
While the drop steps down the primary tensor spectrum by $(H_1/H_0)^2$, the associated spike in the slow-roll parameter $\epsilon\equiv-\dot H/H^2$ excites sub-horizon curvature modes into a narrow peak---even when $H$ changes by less than a percent.
The resulting scalar-induced gravitational waves exceed the primary signal by orders of magnitude and can reach the projected sensitivities of LISA, DECIGO, and the Einstein Telescope (ET), provided astrophysical foregrounds can be subtracted.

A central question is how large this induced signal can be within a self-consistent inflationary background, and how sensitive it is to ultraviolet (UV) physics.
Making the transition sharper does not enhance the signal indefinitely.
Even for $b\gg H_0$, $\epsilon(t)$ remains elevated over a time interval $L/b$ between the two wings of the feature, where $L=\ln(4\emx/\eb)$, so cosmic expansion appreciably suppresses the scalar peak once $H_0L/b\sim1$.
Taking into account expansion across both wings yields an analytic description of the peak and excited-mode energy density that reproduces our numerical results to within $9\%$.
For an initial curvature spectrum normalised to its CMB amplitude and vanishing higher-derivative couplings, requiring the energy density of excited scalar quanta to remain below the post-drop inflaton kinetic energy bounds the curvature peak at $\Pz^{\rm peak}\simeq4.8\times10^{-3}$. This value is below the central PBH overproduction bounds.
Imposing perturbative control over scalar self-interactions at the feature scale $\omega=b$ tightens this limit further to  $8.9\times10^{-4}$ where the two bounds coincide near $b/H_1\simeq5.8$.

Inflation is described by an effective field theory (EFT) valid below a UV cutoff $\Lambda_{\rm UV}$~\cite{Weinberg:2008hq}, which may lie well below the Planck mass $\MP$, for example, near $\MP/\sqrt{N}$ in the presence of $N$ light species~\cite{Dvali:2007hz}.
Higher-derivative operators are most relevant precisely where time derivatives are the largest, namely across a sharp feature.
Among the EFT operators coupling the inflaton to gravity, the operator $\phi\GB$ with $\GB$ defined in~\eqref{e:2.2} appears at the lowest suppression order~\cite{Weinberg:2008hq}.
Treated at linear order in its coefficient, as required within the regime of validity of the EFT, this EFT operator enters both the tensor and curvature perturbation equations in a way that depends on $H(t)$ alone (see also~\cite{Koshelev:2022wqj,Tokareva:2023mrt,Cheng:2025gyh}).

Inflation with the EFT operator, including PBH formation and induced gravitational waves, has been studied for specific coupling functions and potentials~\cite{Kawai:1999pw,Satoh:2008ck,Guo:2010jr,Kawai:2021edk,Kawaguchi:2022nku}.
Here our analysis applies to any model reducible to~\eqref{e:1.1}, and every benchmark is checked against the consistency conditions of section~\ref{sec:setup}, including two causality requirements: the flat-space dispersion bound of~\cite{Hong:2023zgm} linking the EFT operator scale $\Lambda$ to $\Lambda_{\rm UV}$, and the absence of a resolvable graviton time advance on the inflating background~\cite{CarrilloGonzalez:2025fqq}.
A key result of our study is the stability of the standard two-derivative prediction for scalar-induced gravitational waves against these leading EFT corrections.
We find that the corrections coming from the lowest dimension EFT operator, scalar Gauss-Bonnet coupling, leads to limited corrections to the 
Combined with background realisability ($V\geq0$), perturbative stability, and flat-space causality, this limits the shift of the induced peak due to the EFT operator to at most $21\%$ across our benchmarks---an effect largely degenerate with small adjustments of the background parameters.

Finally, we test when the Hubble history $H(t)$ alone suffices to predict the gravitational-wave signal in multi-field inflation.
Without higher-derivative operators, $H(t)$ always fixes the primary tensor spectrum exactly.
For the curvature perturbation and induced gravitational waves, however, we show in appendix~\ref{app:twofield} that the single-field reduction reproduces the two-field peak to better than $0.06\%$ along a curved trajectory with an orthogonal field much heavier than $b$. At the same-time, the attempt of Hubble drop description underestimates the induced signal by more than thirteen orders of magnitude in the two-stage model of~\cite{Wang:2024vfv}, where a light second field carries negligible kinetic energy during the drop before converting its isocurvature fluctuations into the late-time curvature perturbation.

The paper is organised as follows.
Section~\ref{sec:setup} sets up the EFT action, background profile, and consistency conditions.
Section~\ref{sec:tensor} derives the primary tensor spectrum and verifies background causality for gravitons.
Section~\ref{sec:scalar} computes the scalar spectrum and induced gravitational waves for three detector benchmarks.
Section~\ref{sec:analytic} develops our analytic description of the peak, back-reaction and perturbativity limits, and the bounds on the effect of the EFT operator and its degeneracy with changes in the background parameters.
Section~\ref{sec:allowed} combines these constraints to determine the maximum achievable signal and map the allowed region in the $(b,\Lambda_{\rm UV})$ plane, where the cutoff hierarchy $\Lambda_{\rm UV}\geq3b$ proves the strictest condition under gravitational-strength matching.
Section~\ref{sec:concl} summarises our conclusions.
Appendices~\ref{app:twofield} and~\ref{app:gbpeak} present the two-field tests and the two-wing expansion calculation, respectively.
Throughout, we use $\MP=2.4\times10^{18}\,\mathrm{GeV}$, dots denote derivatives with respect to cosmic time $t$, and $\tau$ is conformal time.

\section{Setup and consistency conditions}\label{sec:setup}
We assume that the same perturbative EFT describes inflation, preheating, and the subsequent evolution of the Universe.
We consider the action
\begin{equation}\label{e:2.1}
 S=\int d^4x\,\sqrt{-g}\left[\frac{\MP^2}{2}R-\frac12(\partial\phi)^2-V(\phi)+\frac{4\gamma\MP^2}{\Lambda^3}\phi\GB\right],\qquad \gamma=\pm1,
\end{equation}
where the Gauss--Bonnet invariant is
\begin{equation}\label{e:2.2}
 \GB=R_{\mu\nu\lambda\rho}^2-4R_{\mu\nu}^2+R^2,
\end{equation}
and the normalisation is chosen so that $\Lambda$ is of the order of the energy at which graviton scattering through this EFT operator would violate perturbative unitarity~\cite{Bhattacharjee:2016ohe}. The EFT itself breaks down at a lower scale, the UV cutoff $\Lambda_{\rm UV}$ set by the mass of the lightest heavy states omitted from~\eqref{e:2.1}, which suppresses the remaining higher-derivative operators. Causality bound links $\Lambda_{\rm UV}$ and $\Lambda$. Dispersion relations for graviton and scalar scattering constrain the coefficient of $\phi\GB$ in~\eqref{e:2.1} in terms of the UV cutoff~\cite{Hong:2023zgm} (see also~\cite{Serra:2022pzl}), yielding
\begin{equation}\label{e:2.3}
 \Lambda_{\rm UV}\le\left[7.16\ln\frac{\Lambda_{\rm UV}}{m_{\rm IR}}\right]^{1/4}\frac{\Lambda^{3/2}}{(8\MP)^{1/2}}
 \simeq 0.8\left(\frac{\Lambda^3}{\MP}\right)^{1/2},
\end{equation}
where $m_{\rm IR}$ is the infrared cutoff of the dispersion relations, of order the Hubble rate. Here $7.16$ is the largest value allowed in~\cite{Hong:2023zgm} across the parameter space of $\phi\GB$ and the cubic curvature operator. This bound is independent of the sign $\gamma$, the coefficient of $(\partial\phi)^4$, and any shift symmetry, and it tightens if higher-order operators are tuned to be small. In particular, $\phi\GB$ alone is not causal. The bound is derived in flat space at leading logarithmic order and was tested for $\ln(\Lambda_{\rm UV}/m_{\rm IR})\ge20$~\cite{Hong:2023zgm}. Applying it with $m_{\rm IR}=H_0$ gives $\ln(\Lambda_{\rm UV}/H_0)\simeq4\text{--}7$ at the upper bound in our benchmarks below, so corrections of relative order $1/\ln(\Lambda_{\rm UV}/H_0)$ are expected. However, because~\eqref{e:2.3} depends on the bracket only to the power $1/4$, it still provides an indicative estimate of the maximal allowed $\Lambda_{\rm UV}$.

We assume that the inflaton couples to the heavy states at $\Lambda_{\rm UV}$ with gravitational strength, so that higher-dimensional operators are organised as $\MP^2\Lambda_{\rm UV}^2 F$, where $F$ is a function of $\nabla/\Lambda_{\rm UV}$, $R/\Lambda_{\rm UV}^2$, and $\partial\phi/(\MP\Lambda_{\rm UV})$~\cite{Hong:2023zgm}. The coefficient of $\phi\GB$ is then of order $\MP/\Lambda_{\rm UV}^2$, giving
\begin{equation}\label{e:2.4}
 \Lambda_{\rm UV}\sim\left(\frac{\Lambda^3}{4\MP}\right)^{1/2},
\end{equation}
roughly $0.6$ of the causality upper bound~\eqref{e:2.3}, while operators such as $(\partial\phi)^4$ are suppressed by $\dot\phi^2/(\MP^2\Lambda_{\rm UV}^2)\le5\times10^{-3}$ in our benchmarks. We also assume that the EFT operator remains linear in $\phi$ over the field excursion across the drop~\eqref{e:2.5}. Neglecting the slow background drift during the transition gives
\begin{equation}\label{e:2.5}
 \Delta\phi=\pi\MP\left(\frac{\Delta H}{b}\right)^{1/2}\simeq(0.10\text{--}0.57)\,\MP.
\end{equation}
Note that the EFT requires the transition rate $b$, rather than the total energy density $\rho$, to lie below the cutoff: in our benchmarks, $\rho^{1/4}\simeq(0.15\text{--}0.53)\,\Lambda$, which is $1.9$--$6.4$ times the causality upper bound~\eqref{e:2.3} on $\Lambda_{\rm UV}$ (or $11$--$96$$\,\Lambda_{\rm UV}$ for $\Lambda_{\rm UV}=3b$).

At zeroth order in the EFT operator, the background Friedmann equations read~\cite{Liddle:1994dx}
\begin{equation}\label{e:2.6}
 \dot\phi^2=-2\MP^2\dot H,\qquad V=\MP^2\left(3H^2+\dot H\right),
\end{equation}
fixing both the scalar velocity and the potential in terms of $H(t)$, while the EFT operator enters the perturbation equations at fixed $\Lambda$ through the sign $s\equiv\gamma\,\operatorname{sign}\dot\phi$. Away from the feature, inflation proceeds in slow roll with a constant $\eb\ll1$. The background solves
\begin{equation}\label{e:2.7}
 \dot H=-\eb H^2-\tfrac12 b\,\Delta H\sech^2(bt),
\end{equation}
which reduces to~\eqref{e:1.1} up to the slow drift of $H$. We set $H(0)=(H_0+H_1)/2$. It follows that
\begin{equation}\label{e:2.8}
 \epsilon(t)\equiv-\frac{\dot H}{H^2}=\eb+\frac{b\,\Delta H}{2H^2\cosh^2(bt)},\qquad
 \emx\equiv\frac{b\,\Delta H}{2H_0H_1}.
\end{equation}
We denote by $a$ the scale factor, by $a_c$ its value at $t=0$ (the centre of the Hubble drop), and by $a_{\rm end}$ its value at the end of inflation. The number of e-folds elapsed from the Hubble drop to the end of inflation is
\begin{equation}\label{e:2.9}
 N_*\equiv\ln\left(\frac{a_{\rm end}}{a_c}\right).
\end{equation}
The curvature and tensor spectra just before the feature are
\begin{equation}\label{e:2.10}
 \Pz^{(0)}=\frac{H_0^2}{8\pi^2\eb\MP^2},\qquad \PT^{(0)}=\frac{2H_0^2}{\pi^2\MP^2}.
\end{equation}
A model is specified by $H_0$, $H_1$, $b$, $\eb$, $N_*$, $\Lambda$, $\Lambda_{\rm UV}$, and $s$. We retain only models that satisfy the following consistency conditions, combining observational limits, background realisability, stability, and control of the approximations:
\begin{enumerate}[label=(\roman*),leftmargin=2.65em,itemsep=1.5pt plus.5pt minus 1pt,topsep=4pt]
\item \textbf{CMB:} $H_0\le4.5\times10^{13}\,$GeV from the tensor-to-scalar ratio $r<0.034$~\cite{Balkenhol:2025wms}, and $\Pz=A_s=2.1\times10^{-9}$ at the CMB pivot scale~\cite{Planck:2018jri};
\item \textbf{Realisable profile:} $V\ge0$, which requires $\epsilon\le3$; we restrict the feature parameter in~\eqref{e:2.8} to $\emx\le2.5$. It differs from the maximum of $\epsilon(t)$ by a slow-roll correction. For example, in B the two values are $2.5$ and $2.505$, respectively;
\item \textbf{Stability:} the kinetic and gradient coefficients in~\eqref{e:3.3} and~\eqref{e:4.1} remain positive at all times;
\item \textbf{Perturbative control of the EFT operator:} we check that the corrections linear in $g\equiv sc$ to the kinetic and gradient coefficients and to the induced peak remain subleading relative to their values at $g=0$. The parameter $c$ is defined in~\eqref{e:4.3};
\item \textbf{Validity of the EFT and causality:} $\Lambda_{\rm UV}\ge3b$ together with the causality bound~\eqref{e:2.3}, ensuring that the frequencies and momenta $k/a\le b$ of the excited modes lie safely below the cutoff; such a scale $\Lambda_{\rm UV}$ exists provided the right-hand side of~\eqref{e:2.3} is at least $3b$;
\item \textbf{Back-reaction:} we require $\rho_{\rm exc}<\eb H_1^2\MP^2$, where we integrate the occupation numbers of the scalar modes as in~\eqref{e:5.11}. We test perturbativity of their self-interactions separately using~\eqref{e:5.14};
\item \textbf{Observations:} the gravitational-wave signal lies below the LIGO--Virgo--KAGRA (LVK) bound~\cite{LIGOScientific:2026mjf}, and the peak of $\Pz$ lies below the PBH overproduction bound, evaluated for Gaussian perturbations as in~\cite{Young:2019yug,Musco:2020jjb,Gow:2020bzo} using the abundance constraints of~\cite{Carr:2020gox,Green:2020jor,Carr:2026hot}: $1.2\times10^{-2}$ at $10^{12}$--$10^{14}\,$Mpc$^{-1}$ and $6\times10^{-3}$ at $10^{16}\,$Mpc$^{-1}$ for peaks of our width, within a factor of $2.3$ (weaker bounds are found in~\cite{Kushwaha:2026msi}). We restrict $N_*$ so that the signals fall in the frequency bands of figure~\ref{fig:3}; at lower frequencies, limits from CMB spectral distortions~\cite{Chluba:2015bqa} and pulsar timing arrays~\cite{NANOGrav:2023gor} apply instead.
\end{enumerate}

\section{Tensor modes}\label{sec:tensor}
\subsection{Mode equation and primary tensor spectrum}\label{sec:primary}

For the action \eqref{e:2.1}, the transverse-traceless tensor perturbation $h_{ij}$ has the quadratic action \cite{Kobayashi:2011nu,Kawai:1999pw,Satoh:2008ck,Guo:2010jr}
\begin{equation}\label{e:3.1}
 S_T=\frac{\MP^2}{8}\int dt\,d^3x\,a^3
 \left[G_T\dot h_{ij}^2-F_T\frac{(\partial h_{ij})^2}{a^2}\right],
\end{equation}
with coefficients
\begin{equation}\label{e:3.2}
 G_T=1+\frac{32\gamma\dot\phi H}{\Lambda^3},\qquad
 F_T=1+\frac{32\gamma\ddot\phi}{\Lambda^3}.
\end{equation}
Because these corrections in~\eqref{e:3.2} are already of first order in the EFT operator, we may substitute the zeroth-order relation~\eqref{e:2.6} $\dot\phi=\MP\sqrt{-2\dot H}\,\operatorname{sign}\dot\phi$ inside them. Each polarisation with comoving momentum $k$ in~\eqref{e:3.1} then obeys
\begin{equation}\label{e:3.3}
 \frac{d}{dt}\left[a^3\left(1+\frac{32s\MP}{\Lambda^3}H\sqrt{-2\dot H}\right)\dot h_k\right]
 +a\left(1-\frac{32s\MP}{\Lambda^3}\frac{\ddot H}{\sqrt{-2\dot H}}\right)k^2 h_k=0,
\end{equation}
which depends on $H(t)$ alone. We write $h_k=h_{k,0}+g h_{k,1}$ and differentiate~\eqref{e:3.3} at $g=sc=0$ to obtain the equation for $h_{k,1}$. Only the interference of $h_{k,1}$ with $h_{k,0}$ contributes to the change in the power spectrum at this order.

Identifying the two brackets with $G_T$ and $F_T$, on the profile \eqref{e:1.1} we find
\begin{equation}\label{e:3.4}
 G_T=1+2s\delta\frac{H}{b}\sech(bt),\quad
 F_T=1-2s\delta\sech(bt)\tanh(bt),\quad
 \delta\equiv\frac{16\MP b^{3/2}\Delta H^{1/2}}{\Lambda^3}.
\end{equation}
Substituting \eqref{e:3.4} into \eqref{e:3.3} and expanding to linear order in $\delta$ gives the general mode equation on the inflating background,
\begin{equation}\label{e:3.5}
 \begin{aligned}
 \ddot h_k&+\left[3H+2s\delta\sech(bt)\left(\frac{\dot H}{b}-H\tanh(bt)\right)\right]\dot h_k\\
 &+\left[1-2s\delta\sech(bt)\left(\tanh(bt)+\frac{H}{b}\right)\right]\frac{k^2}{a^2}h_k=0.
 \end{aligned}
\end{equation}
For modes well inside the horizon ($k/a_c\gg H_0$) during a sharp drop ($b\gg H_0$), cosmic expansion over the duration $1/b$ can be neglected ($a\simeq a_c$) and the $O(\delta H/b)$ terms are suppressed relative to the leading gradient correction, reducing \eqref{e:3.5} to
\begin{equation}\label{e:3.6}
 \ddot h_k+\left[1-2s\delta\sech(bt)\tanh(bt)\right]\frac{k^2}{a_c^2}h_k=0.
\end{equation}

How do the drop and the EFT operator shape the primary tensor spectrum? Long before the feature, $a=-1/(H_0\tau)$ and the tensor modes start in the Bunch--Davies vacuum; long after it, $a=-1/(H_1\tau)$ (with a shifted origin of $\tau$), so the mode becomes a mixture of positive and negative frequencies:
\begin{equation}\label{e:3.7}
 h_k=\frac{H_0}{\MP k^{3/2}}(1+ik\tau)e^{-ik\tau}
 \longrightarrow
 \frac{H_1}{\MP k^{3/2}}\left[\alpha_k(1+ik\tau)e^{-ik\tau}
 +\beta_k(1-ik\tau)e^{ik\tau}\right].
\end{equation}
To obtain the Bogolyubov coefficients, we project the numerical solution of~\eqref{e:3.3} onto the positive-frequency mode $u_k$ after the drop and its complex conjugate. Writing $W(u,v)=a^2(uv'-u'v)$, with primes denoting derivatives with respect to $\tau$, we have
\begin{equation}\label{e:3.12}
 \alpha_k=\frac{W(h_k,u_k^*)}{W(u_k,u_k^*)},\qquad
 \beta_k=\frac{W(u_k,h_k)}{W(u_k,u_k^*)},\qquad
 W(u_k,u_k^*)=\frac{2i}{\MP^2}.
\end{equation}
Wronskian conservation in~\eqref{e:3.12} gives $|\alpha_k|^2-|\beta_k|^2=1$. Across the drop, the conserved product is $G_T W$, with $G_T\simeq1$ on the plateaux. After horizon exit $u_k$ and $u_k^*$ approach the same real constant, so $\PT(k)\equiv 2k^3|h_k|^2/\pi^2$ becomes
\begin{equation}\label{e:3.13}
 \PT(k)=\frac{2H_1^2}{\pi^2\MP^2}|\alpha_k+\beta_k|^2
 =\frac{H_1^2}{H_0^2}\PT^{(0)}|\alpha_k+\beta_k|^2,\qquad
 \PT^{(0)}\equiv\frac{2H_0^2}{\pi^2\MP^2},
\end{equation}
where $\PT^{(0)}$ is the unperturbed de Sitter tensor spectrum before the feature. Two limits admit a simple analytical treatment.

\begin{figure}[!htb]\centering
\includegraphics[width=.94\linewidth,keepaspectratio]{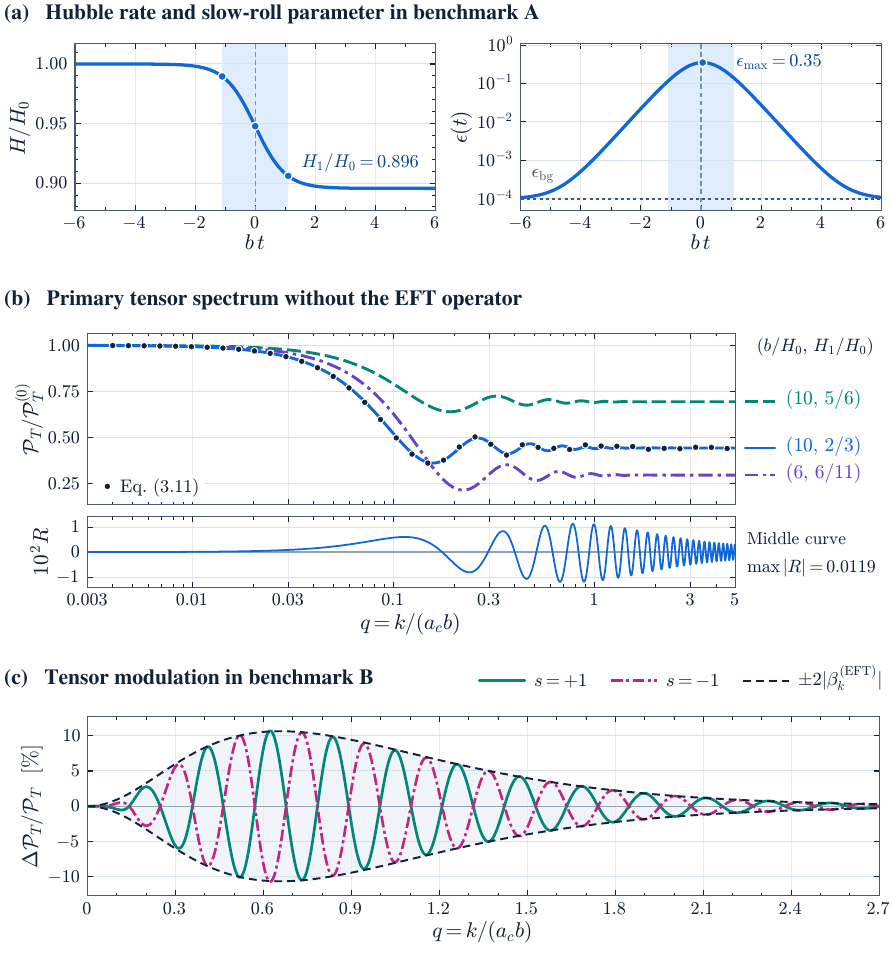}
\caption{(a) The Hubble rate~\eqref{e:1.1} and $\epsilon(t)$ of~\eqref{e:2.8} for benchmark A. The shaded interval contains the central $80\%$ of the drop. The three dots on the left mark $10\%$, $50\%$, and $90\%$ of $\Delta H$.
(b) Primary tensor spectra for three drops without the EFT operator, neglecting slow-roll drift. These examples illustrate the tensor transfer function at fixed $b/H_0$ and $H_1/H_0$. The dots show the instantaneous limit~\eqref{e:3.16} for the middle curve. Below it we plot $R=(\PT^{\rm num}-\PT^{\rm inst})/\PT^{(0)}$ for the same parameters.
(c) Fractional change of the primary spectrum at first order in $sc$ relative to $c=0$ for benchmark B, with $c=0.7$ and $\delta\simeq0.0785$. The dashed curves give the leading approximation to the envelope, $\pm2|\beta_k^{(\rm EFT)}|$ from~\eqref{e:3.18}.}
\label{fig:1}
\end{figure}

Consider first an instantaneous drop without the EFT operator, neglecting $\eb$. At the transition $a=a_c$ is continuous, while $H$ jumps from $H_0$ to $H_1$. Integrating~\eqref{e:3.3} across the drop gives continuity of $h_k$ and $a^2 h_k'$~\cite{Pi:2019ihn,Deruelle:1995kd}. The origin of conformal time differs on the two de Sitter branches. At the matching surface the phases $-k\tau$ on the two branches are therefore $y_0=k/(a_c H_0)$ and $y=k/(a_c H_1)$, respectively. Matching the modes in~\eqref{e:3.7} gives
\begin{equation}\label{e:3.15}
 \alpha_k=\left(1+\frac{i\Delta H}{2H_1 y}\right)e^{i(y_0-y)},\qquad
 \beta_k=-\frac{i\Delta H}{2H_1 y}e^{i(y_0+y)}.
\end{equation}
Substituting these coefficients from~\eqref{e:3.15} into~\eqref{e:3.13}, we obtain for all $k$
\begin{equation}\label{e:3.16}
 \frac{\PT}{\PT^{(0)}}=\frac{H_1^2}{H_0^2}
 +\frac{H_1\Delta H}{H_0^2}\frac{\sin 2y}{y}
 +\frac{\Delta H^2}{H_0^2}\frac{\sin^2 y}{y^2},\qquad
 y\equiv\frac{k}{a_c H_1}.
\end{equation}
Thus the spectrum without the EFT operator is a step from $\PT^{(0)}$ at $k\ll a_c H_1$ down to $(H_1/H_0)^2\PT^{(0)}$ at $k\gg a_c b$ (figure~\ref{fig:1}(b)). Equation \eqref{e:3.16} agrees with the numerical spectrum for $b=10H_0$ to within $0.012\,\PT^{(0)}$, while a finite transition rate $b$ cuts off the oscillations for $k>a_c b$.

For the correction from the EFT operator we consider modes well inside the horizon during the drop. With $x=bt$ and $q=k/(a_c b)$, eq.~\eqref{e:3.6} reads $d^2h_k/dx^2+q^2h_k=2s\delta q^2\sech x\tanh x\,h_k$. To first order in $\delta$ we may substitute the incoming wave $e^{-iqx}$ on the right-hand side. Projecting onto the outgoing negative-frequency wave gives
\begin{equation}\label{e:3.17}
 \beta_k=\frac{s\delta q}{i}\int_{-\infty}^{\infty}\!dx\,\sech x\tanh x\,e^{-2iqx}
 \!=\!-2s\delta q^2\int_{-\infty}^{\infty}\!dx\,\sech x\,e^{-2iqx}
 \!=\!-\frac{2\pi s\delta q^2}{\cosh(\pi q)},
\end{equation}
where we used $\sech x\tanh x=-d(\sech x)/dx$ in~\eqref{e:3.17}. Together with the contribution of the smooth drop at first order in $\Delta H/b$, this gives
\begin{equation}\label{e:3.18}
 |\beta_k^{(\rm drop)}|=\frac{\pi\,\Delta H}{2b\sinh(\pi q)}
 \qquad\text{and}\qquad
 |\beta_k^{(\rm EFT)}|=\frac{2\pi\delta\, q^2}{\cosh(\pi q)},\qquad
 q\equiv \frac{k}{a_c b}.
\end{equation}
The relative phase of the two contributions matters for the power spectrum. For $y\gg1$, $\alpha_k^{(0)}\simeq e^{i(y_0-y)}$. The perturbation in~\eqref{e:3.6} is odd in time, so its integral vanishes and $\alpha_k$ receives no correction at this order in $\delta$ and $H_0/b$. Returning to the de Sitter basis of~\eqref{e:3.7} gives
\begin{equation}\label{e:3.19}
 \beta_k^{(\rm EFT)}=\frac{2\pi s\delta\, q^2}{\cosh(\pi q)}e^{i(y_0+y)},\qquad
 q\equiv\frac{k}{a_c b}=\frac{H_1}{b}\,y,
\end{equation}
\begingroup
\setlength{\abovedisplayskip}{5pt plus 1pt minus 3pt}
\setlength{\belowdisplayskip}{5pt plus 1pt minus 3pt}
\setlength{\abovedisplayshortskip}{1pt}
\setlength{\belowdisplayshortskip}{3pt plus 1pt minus 2pt}
\enlargethispage{7pt}%
where the positive sign reflects the relative factor of $-i/(+i)=-1$ between the sub-horizon limits of $(1+ik\tau)e^{-ik\tau}$ and $(1-ik\tau)e^{ik\tau}$. Adding \eqref{e:3.19} to the instantaneous-drop coefficients and evaluating $\PT/\PT^{(0)}=(H_1/H_0)^2|\alpha_k+\beta_k|^2$ to first order in $\delta$ gives the primary tensor spectrum,
\begin{equation}\label{e:3.20}
 \frac{\PT(k)}{\PT^{(0)}}\simeq\frac{H_1^2}{H_0^2}
 +\frac{H_1\Delta H}{H_0^2}\frac{\sin 2y}{y}
 +\frac{\Delta H^2}{H_0^2}\frac{\sin^2 y}{y^2}
 +\frac{H_1^2}{H_0^2}\frac{4\pi s\delta\, q^2}{\cosh(\pi q)}\cos(2y),
\end{equation}
where we dropped the cross term proportional to $\delta\,\Delta H/(H_1 y)\sim\delta\,\Delta H/b$ at $q\sim1$, which is of the same subleading order in $H_0/b$ as the neglected kinetic term $G_T-1$ and cosmic expansion during the drop. For $k\ll a_c b$ ($q\ll1$), the $q^2$ prefactor suppresses the EFT operator term and \eqref{e:3.20} reduces to the step \eqref{e:3.16}; for $k\sim a_c b$ ($q\sim1$, $y\gg1$), the background oscillations decay and leave the lower plateau $(H_1/H_0)^2\PT^{(0)}$ modulated by $\cos(2y)$ with envelope $\pm2|\beta_k^{(\rm EFT)}|$, shifted by $\pi/2$ relative to the $\sin(2y)$ background oscillations and reversed in sign when $s\to-s$.

If inflation is followed by radiation domination, tensor modes re-enter the horizon with fractional energy density $\Om=\PT/24$ per logarithmic interval of $k$. Redshifting to today at frequency $f=k/(2\pi a_0)$ \cite{Caprini:2018mtu} yields
\begin{equation}\label{e:3.21}
 h^2\Om^{\rm prim}(f)=6.8\times10^{-7}
 \left(\frac{g_*}{106.75}\right)^{-1/3}\PT(k),\qquad
 f=1.55\times10^{-15}\,{\rm Hz}\,\frac{k}{{\rm Mpc}^{-1}},
\end{equation}
where $h$ is the reduced Hubble constant, $a_0$ is the present scale factor, and $g_*$ is the effective number of relativistic degrees of freedom at horizon re-entry. Condition (i) limits the pre-feature plateau to $h^2\Om^{\rm prim}\lesssim4.8\times10^{-17}$. For instantaneous reheating, entropy conservation together with~\eqref{e:2.9} gives
\begin{equation}\label{e:3.22}
 f_{\rm end}\simeq1.2333\times10^8\,{\rm Hz}
 \left(\frac{H_{\rm end}}{3\times10^{13}\,{\rm GeV}}\right)^{1/2},
 \quad f(k)=\frac{k}{a_cH_1}\,e^{-N_*}\frac{H_1}{H_{\rm end}}\,f_{\rm end}.
\end{equation}
Here $H_{\rm end}$ in~\eqref{e:3.22} is the Hubble rate at the end of inflation. We used $g_*=g_{*s}=106.75$ at reheating, $T_0=2.7255\,$K and $g_{*s,0}=43/11$. For the frequency assignment in table~\ref{tab:1} we neglect the subsequent slow drift and set $H_{\rm end}=H_1$. Continuing the same slow roll for $N_*$ e-folds would multiply the frequencies by approximately $\exp(\eb N_*/2)$, a $5.6\%$ effect in B.

\subsection{Graviton sound speed and causality on the inflating background}\label{sec:causality}

From \eqref{e:3.4}, the squared graviton sound speed $c_T^2=F_T/G_T$ deviates from unity by at most $1.28\,\delta$, making gravitons briefly superluminal over a duration of order $1/b$. Does this transient superluminality violate causality on the inflating background? Assuming that matter couples minimally to the metric of \eqref{e:2.1}, causality requires that no graviton mode acquire a resolvable time advance relative to a minimally coupled high-energy mode propagating at unit speed \cite{CarrilloGonzalez:2025fqq}. Introducing conformal time $\tau$, defined by $d\tau=dt/a(t)$, the comoving spatial advance (or delay) accumulated by a graviton between cosmic times $t_1$ and $t_2$ is
\begin{equation}\label{e:3.23}
 \Delta\tau\equiv\int_{\,\tau(t_1)}^{\,\tau(t_2)}(c_T-1)\,d\tau
 =\int_{t_1}^{t_2}\frac{c_T-1}{a(t)}\,dt.
\end{equation}
For a wave packet of comoving momentum $k$ (and spatial width at least of order $1/k$), this shift is unresolvable if $k|\Delta\tau|\le 1$.

\endgroup
At first order in the EFT operator ($\delta\ll1$), we have $c_T-1\simeq\tfrac12(c_T^2-1)$ with
\begin{equation}\label{e:3.24}
 c_T^2-1=\frac{32\gamma a}{\Lambda^3}\frac{d}{dt}\left(\frac{\dot\phi}{a}\right).
\end{equation}
Substituting \eqref{e:3.24} into \eqref{e:3.23}, the factor of $a$ cancels and the integral reduces to a boundary term:
\begin{equation}\label{e:3.25}
 \Delta\tau\simeq\frac{16\gamma}{\Lambda^3}\left[\frac{\dot\phi}{a}\right]_{t_1}^{t_2}.
\end{equation}
Two distinct physical situations must be checked. First, for a mode that crosses the entire feature ($bt_1\ll-1$, $bt_2\gg1$), the inflaton velocity $\dot\phi$ returns to its small slow-roll value on both sides, so the net shift vanishes up to slow-roll corrections. Second, between any two intermediate times, to leading order in $H_0/b$ the shift is maximised when one endpoint sits at the centre of the feature ($t=0$, where $|\dot\phi|=\MP\sqrt{b\,\Delta H}$ and $a=a_c$) and the other lies far away. For $s=+1$, this produces a transient advance before $t=0$ that is subsequently undone as the mode crosses the second half of the drop; for $s=-1$, a mode whose physical momentum redshifts below the EFT cutoff during the feature can experience only the second half and therefore retain the advance after $t=0$.

In both cases, equation \eqref{e:3.25} bounds the accumulated phase shift by
\begin{equation}\label{e:3.26}
 k|\Delta\tau|\le\frac{16\MP(b\,\Delta H)^{1/2}}{\Lambda^3}\frac{k}{a(t_1)}
 =\delta\,\frac{k}{a(t_1)b}.
\end{equation}
The strongest test comes from the highest physical momentum described by the EFT, $k/a(t_1)=\Lambda_{\rm UV}$. Eliminating $\Lambda^{-3}$ via the flat-space causality bound \eqref{e:2.3} (with $m_{\rm IR}=H_0$) gives
\begin{equation}\label{e:3.27}
 k|\Delta\tau|\le2\left[7.16\ln\frac{\Lambda_{\rm UV}}{H_0}\right]^{1/2}
 \frac{(b\,\Delta H)^{1/2}}{\Lambda_{\rm UV}}.
\end{equation}
Thus the flat-space positivity and causality bound \eqref{e:2.3} also limits the background time advance. Because \eqref{e:3.27} is evaluated right at the cutoff boundary $k/a(t_1)=\Lambda_{\rm UV}$, it serves as an estimate rather than a proof of control over omitted higher-derivative operators at that momentum. Numerically, $k|\Delta\tau|$ is bounded by $0.032$, $0.39$, and $0.003$ at the largest allowed cutoff in A, B, and C, respectively, and reaches $0.84$ at the boundary $\Lambda_{\rm UV}=3b$ (where \eqref{e:2.3} is saturated) for $b=6H_0$ and $\emx=2.5$. The advance therefore remains unresolvable, albeit with a narrow margin at that boundary (see also \cite{Serra:2022pzl}), while the slow-roll velocity adds less than $0.05$.

Finally, can the EFT operator enhance the primary gravitational-wave signal above the unperturbed step \eqref{e:3.16} while preserving causality? In the combined spectrum \eqref{e:3.20}, the EFT operator modulates the lower plateau $(H_1/H_0)^2\PT^{(0)}$ by a term of relative size $\pm2|\beta_k^{(\rm EFT)}|$, which peaks near $q=0.66$ at roughly $\pm1.4\,\delta$. Because $\delta=16\MP b^{3/2}\Delta H^{1/2}/\Lambda^3$ is bounded by the causality constraints \eqref{e:2.3} and \eqref{e:3.27}, in A--C the shift can at most partially offset the $(H_1/H_0)^2$ suppression at selected frequencies, and only for one sign of $s$, rather than lift the primary spectrum above its pre-drop value $\PT^{(0)}$. For the benchmarks in table~\ref{tab:1}, the maximum modulation of the primary signal is $0.0836\%$ in A, $10.7\%$ in B, and~$0.00285\%$~in~C, so primary gravitational waves remain well below the scalar-induced peak and far from detector sensitivities.

\section{Scalar modes and induced gravitational waves}
\label{sec:scalar}
Let $\zeta$ denote the curvature perturbation on slices of uniform inflaton field;
in the spatially flat gauge, $\zeta=-H\delta\phi/\dot\phi$. Expanding the
scalar quadratic action of~\cite{Kobayashi:2011nu,Satoh:2008ck,Guo:2010jr}
for~\eqref{e:2.1} to first order in the coefficient of the EFT operator and eliminating $\dot\phi$
and $\ddot\phi$ via the background equations, we obtain
\begin{equation}
\label{e:4.1}
  S=\MP^2\int dt\,d^3x\;a^3\left[-\frac{\dot H}{H^2}
  +\frac{16s\MP}{\Lambda^3}\left(H\sqrt{-2\dot H}
  +\frac{\ddot H}{\sqrt{-2\dot H}}\right)\right]
 \left[\dot\zeta^2-\frac{(\partial\zeta)^2}{a^2}\right].
\end{equation}
Denote the first bracket by $Q=\epsilon+\Delta Q$, where
$\Delta Q=-\tfrac12(c_T^2-1)$ at first order. Because $Q$ multiplies
both the kinetic and gradient terms, the sound speed remains $c_s=1$.
Expanding $\dot Q/Q$ to the same order gives a mode equation depending
on $H(t)$ alone (for the $\Delta Q=0$ limit see~\cite{Sasaki:Scalar,Mukhanov:Scalar,Garriga:1999vw}),
\begin{equation}
\label{e:4.2}
  \ddot\zeta_k+\left[3H+\frac{\dot\epsilon}{\epsilon}
  +\frac{d}{dt}\left(\frac{\Delta Q}{\epsilon}\right)\right]\dot\zeta_k
 +\frac{k^2}{a^2}\,\zeta_k=0.
\end{equation}
Expressing $\dot H=-\epsilon H^2$ and $\ddot H$ in terms of $\epsilon$ and
$\dot\epsilon$, the relative correction to the kinetic coefficient $Q$
in~\eqref{e:4.1} takes the form
\begin{equation}
\label{e:4.3}
  \frac{\Delta Q}{\epsilon}=s\,c\,\frac{H}{(H_0H_1)^{1/2}}
  \Big(\frac{\eb}{\epsilon}\Big)^{1/2}
 \left[(1+\epsilon)\frac{H}{b}-\frac{\dot\epsilon}{2b\,\epsilon}\right],
  \qquad
 c\equiv\frac{16\MP\,b}{\Lambda^3}\left(\frac{2H_0H_1}{\eb}\right)^{1/2},
\end{equation}
where $c=\delta/(\eb\emx)^{1/2}$ on the profile~\eqref{e:2.8}.
Near the centre of the drop this correction is negligible, whereas in
the wings ($\epsilon\simeq3\eb$) it reaches about $\mp0.4\,sc$. The scalar
sector is thus more sensitive to the EFT operator than the
tensor sector by $(\eb\emx)^{-1/2}$. In terms of the pre-feature curvature spectrum,
\begin{equation}
\label{e:4.4}
  c=\frac{64\pi\MP^2 b}{\Lambda^3}
  \left(\Pz^{(0)}\frac{H_1}{H_0}\right)^{1/2}.
\end{equation}

Defining the initial condition and Bogolyubov coefficients as in~\eqref{e:3.7}
with $H/\MP$ replaced by $H/(2\MP\sqrt Q)$ on each slow-roll branch, the late-time curvature
spectrum reads
\begin{equation}
\label{e:4.5}
 \Pz(k)\equiv\frac{k^3}{2\pi^2}|\zeta_k|^2
 =\left(\frac{H_1}{H_0}\right)^2\Pz^{(0)}\frac{Q(H_0)}{Q(H_1)}\,|\alpha_k+\beta_k|^2.
\end{equation}
We preserve the slow change of $H$ in~\eqref{e:2.7} when integrating the
modes, but neglect the smooth post-drop tilt when computing the
amplification. Comparing spectra at fixed $\Pz^{(0)}$ means that
$\eb$ denotes the initial value of $Q$ before the drop, with the
background slow-roll parameter adjusted as in~\eqref{e:B.1}.
Differentiating~\eqref{e:4.2} and its initial conditions with respect to
$g=sc$ at $g=0$ and setting $\zeta_{k,1}=\partial_g\zeta_k\big|_{g=0}$, we expand
\begin{equation}
\label{e:4.6}
 \Pz(k)=P_0(k)+gP_1(k),\qquad
 P_0(k)=\frac{k^3}{2\pi^2}|\zeta_{k,0}|^2,\qquad
 P_1(k)=\frac{k^3}{\pi^2}\operatorname{Re}\big(\zeta_{k,0}^*\zeta_{k,1}\big),
\end{equation}
\begingroup
\setlength{\abovedisplayskip}{4pt plus 1pt minus 2pt}
\setlength{\belowdisplayskip}{4pt plus 1pt minus 2pt}
\setlength{\abovedisplayshortskip}{1pt}
\setlength{\belowdisplayshortskip}{2pt plus 1pt minus 1pt}
\setlength{\intextsep}{6pt plus 1pt minus 2pt}
\enlargethispage{5pt}%
where $P_0(k)$ includes the drop at $g=0$. At higher orders in $g$,
omitted EFT operators can contribute alongside repeated insertions of $\phi\GB$.

Upon horizon re-entry during radiation domination, $\zeta$ sources
gravitational waves at second order. We consider this radiation-era contribution.
Excited scalar modes can also source gravitational waves during inflation~\cite{Fumagalli:Excited}.
For Gaussian perturbations well
inside the horizon, the energy density fraction is~\cite{Kohri:2018awv}
\begin{align}
\label{e:4.7}
  \Om^{\rm rad}(k)&=\frac{1}{6}\int_0^\infty\!dv\int_{|1-v|}^{1+v}\!du
  \left[\frac{4v^2-(1+v^2-u^2)^2}{4uv}\right]^2
 I^2(u,v)\,\Pz(kv)\Pz(ku),\\
\label{e:4.8}
  I^2(u,v)&=\frac{9w^2}{32u^6v^6}
  \left\{\left[w\ln\left|\frac{3-(u+v)^2}{3-(u-v)^2}\right|-4uv
 \right]^2+\pi^2w^2\,\theta(u+v-\sqrt3)\right\},
\end{align}
where the prefactor $1/6$ refers to the full integration region in $u,v$. For internal momentum $\mathbf p$, $u=|\mathbf k-\mathbf p|/k$ and $v=|\mathbf p|/k$. Here in~\eqref{e:4.8} $w\equiv u^2+v^2-3$, $\theta$ is the step function, and tensor
oscillations are averaged in $I^2$. Redshifting to today at the
frequency~\eqref{e:3.21} yields
\begin{equation}
\label{e:4.9}
 h^2\Om^{\rm ind}(f)=1.62\times10^{-5}
 \Big(\frac{g_*}{106.75}\Big)^{-1/3}\Om^{\rm rad}(k).
\end{equation}
Expanding $\Om^{\rm ind}(k)=\Omega_0(k)+g\Omega_1(k)$ to first order in $g$,
the shift in peak height at the unperturbed maximum $k_0$ (where
$\Omega_0'(k_0)=0$) is simply $g\Omega_1(k_0)$, while the peak shifts in
wavenumber by $-g\Omega_1'(k_0)/\Omega_0''(k_0)$, where primes denote $d/dk$.

\begin{figure}[!htb]\centering
\includegraphics[width=.99\linewidth,keepaspectratio]{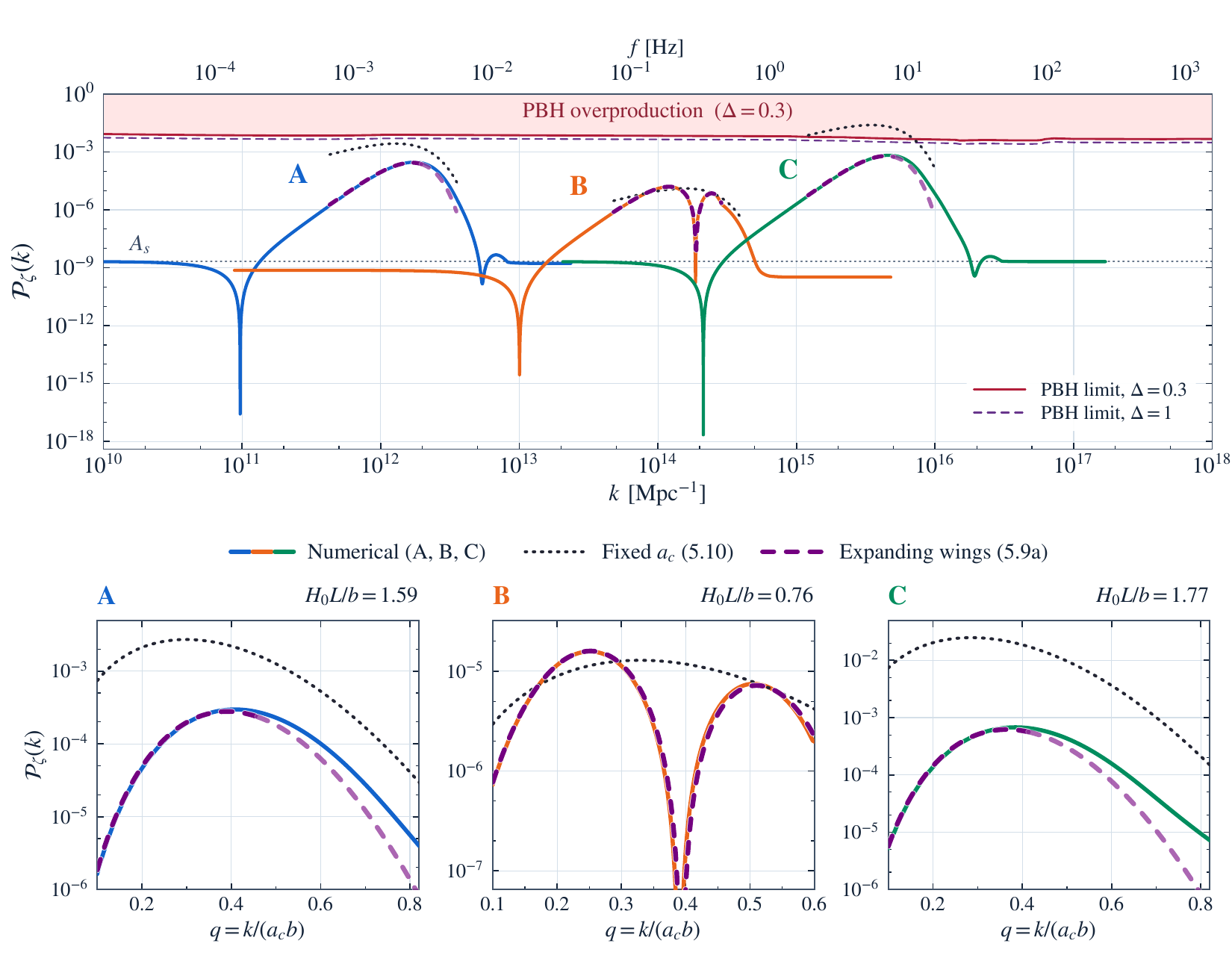}
\caption{Curvature spectra for A, B, and C at $c=0$, averaged beyond the
second peak. Black dotted curves show the fixed-$a_c$ envelope~\eqref{e:5.9}.
The dashed curves show the estimate~\eqref{e:expanding}
including expansion during the drop. Lighter dashes show the extrapolation to $k/a>b$
on the first wing. The lower panels compare the two estimates with the numerical
spectra (solid curves) near the peaks.
The grey dotted line marks $A_s$. The solid and dashed PBH curves give the limits for lognormal peaks with $\Delta=0.3$ and $\Delta=1$ in $\ln k$, respectively. We convert the amplitudes in figure~5 of~\cite{Gow:2020bzo} to peak heights using their eq.~(17).  All three numerical peaks lie below both guides. Only the fixed-$a_c$ envelope for C reaches the shaded region, however, it is deviating from the accurate numerical result.}
\label{fig:2}
\end{figure}

\endgroup
\begin{table}[!htbp]
\centering\footnotesize\renewcommand{\arraystretch}{1.61}\setlength{\tabcolsep}{3pt}
\begin{tabular*}{\linewidth}{@{\extracolsep{\fill}}lccc@{}}
\toprule
 & A & B & C\\
\midrule
$H_0$ [$10^{13}\,$GeV]; $b/H_0$; $H_1/H_0$
 & $0.977;\ 6;\ 0.89552$ & $4.0993;\ 10;\ 2/3$ & $0.138;\ 6;\ 0.99338$\\
$\emx$; $\eb$ & $0.35;\ 10^{-4}$ & $2.5;\ 5.02674\times10^{-3}$ & $0.020;\ 2\times10^{-6}$\\
$\Pz^{(0)}/A_s$; $N_*$ & $1;\ 24.931$ & $0.350032;\ 21.590$ & $1;\ 15.953$\\
\midrule
$\Pz^{\rm peak}$ & $2.97\times10^{-4}$ & $1.58\times10^{-5}$ & $6.77\times10^{-4}$\\
$f_{\rm peak}$; $h^2\Om^{\rm ind}$ at peak & $3.0\,$mHz; $5.28\times10^{-13}$ & $0.201\,$Hz; $1.32\times10^{-15}$ & $8.0\,$Hz; $2.76\times10^{-12}$\\
\eqref{e:5.12} with numerical peak & $0.013$ & $0.025$ & $0.016$\\
$\rho_{\rm exc}/(\eb H_1^2\MP^2)$ from $|\beta_k|^2$ & $0.0885$ & $0.0206$ & $0.422$\\
$(b/H_1)^4\Pz^{\rm peak}$ & $0.598$ & $0.798$ & $0.902$\\
\midrule
$c$; $\Lambda$ [$10^{16}\,$GeV] & $0.1;\ 3.09$ & $0.7;\ 2.47$ & $0.1;\ 1.64$\\
$\Lambda_{\rm UV}/b$; $\delta$ & $53.6;\ 5.92\times10^{-4}$ & $5.0;\ 0.0785$ & $152;\ 2.00\times10^{-5}$\\
Fractional shift of the induced peak & $\pm 4.0\%$ & $\pm 20.7\%$ & $\pm 2.2\%$\\
\bottomrule
\end{tabular*}
\caption{Benchmarks without the EFT operator (first two groups) and with it
(last group). We quote the largest $\Lambda_{\rm UV}$ allowed by
causality~\eqref{e:2.3} for each $\Lambda$. The last row gives
$\Om^{\rm ind}(\Lambda)/\Om^{\rm ind}(\infty)-1$ at the unperturbed peak
to first order in $sc$. The upper sign corresponds to $s=+1$.}
\label{tab:1}
\end{table}

\begin{figure}[!htb]\centering
\includegraphics[width=.93\linewidth,keepaspectratio]{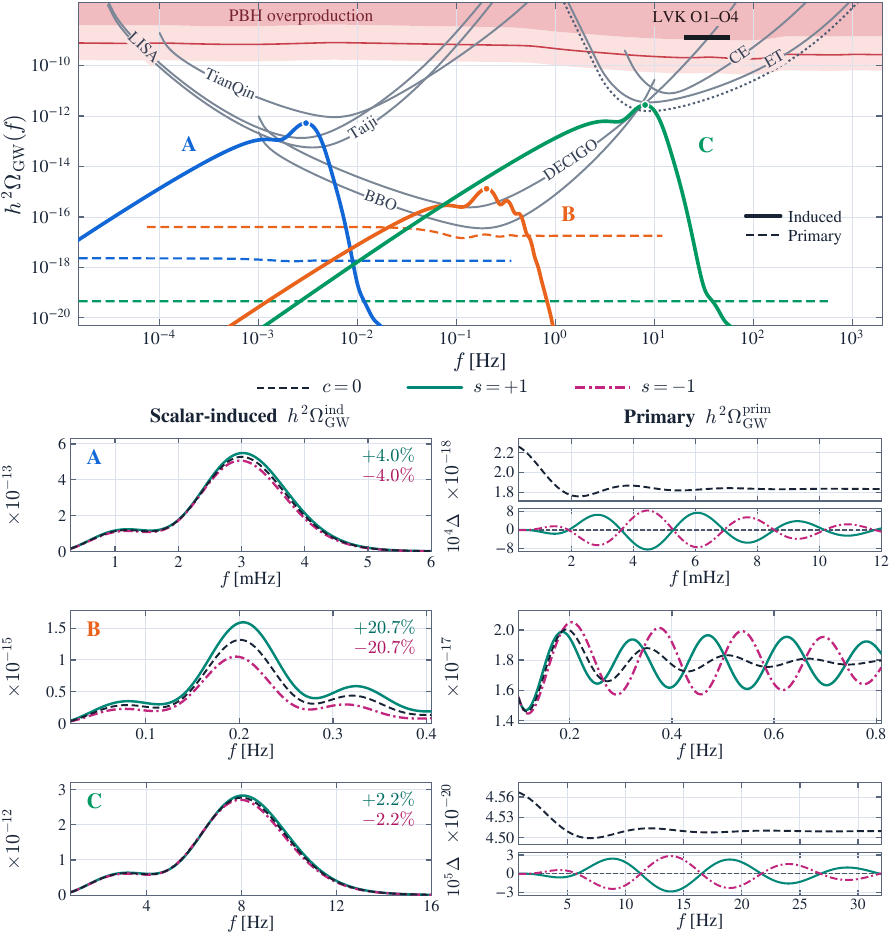}
\caption{Gravitational waves today for A, B, and C of table~\ref{tab:1}.
The top panel shows induced (solid) and primary (dashed) signals at $c=0$, alongside
power-law-integrated sensitivities~\cite{Thrane:2013oya}
for LISA~\cite{LISA:2024hlh},
Taiji~\cite{Luo:2021qji},
DECIGO~\cite{Kawamura:2020pcg},
BBO~\cite{Crowder:2005nr} (3~yr),
TianQin~\cite{Luo:2025sos} (2.5~yr),
ET~\cite{ET:2025xjr} (1~yr solid, 5~yr dotted), and
CE~\cite{Evans:2021gyd} (1~yr), plus the $95\%$ LVK
bound~\cite{LIGOScientific:2026mjf} and PBH band.
The lower panels show induced (left) and primary (right) signals at $c=0$ (dashed)
and to first order in $sc$ for $s=+1$ (solid) and $s=-1$ (dash-dotted),
where $c$ is the coupling in~\eqref{e:4.3}, with $c=(0.1,\,0.7,\,0.1)$ and $\Lambda=(3.09,\,2.47,\,1.64)\times10^{16}\,$GeV for A, B and C. }
\label{fig:3}
\end{figure}

Figure~\ref{fig:2} shows the curvature spectra for the three benchmarks
of table~\ref{tab:1}, chosen to target LISA, DECIGO, and the Einstein
Telescope (ET). Unchanged for $k\ll a_cH_1$, each spectrum dips sharply,
rises by more than four orders of magnitude to a peak at
$k_{\rm peak}/(a_cH_1)=2.74$, $3.76$, and $2.32$ (with full widths at
half maximum of $0.72$, $0.60$, and $0.72$ in $\ln k$ for A, B, and C),
and oscillates back to $(H_1/H_0)^2\Pz^{(0)}$ for $k\gg a_cb$.
Why is the peak largest in C even though $H$ drops by only $0.66\%$?
Because the amplification is governed by $\emx/\eb$, which equals $3500$
in A, $500$ in B, and $10^4$ in C. The induced signals (figure~\ref{fig:3})
peak at $1.08$--$1.11\,k_{\rm peak}$, or
$f_{\rm peak}\simeq(3.03,\,4.06,\,2.57)\,e^{-N_*}f_{\rm end}$, exceeding the
primary tensor spectrum by factors of $2.9\times10^5$, $66$, and $6.1\times10^7$.
Benchmarks A and C set $\Pz^{(0)}=A_s$, whereas B sets $\Pz^{(0)}\simeq0.35\,A_s$
to reflect a persisting red tilt.

\interlinepenalty=10000 The induced peaks in A, B and C lie near the projected sensitivities of LISA, DECIGO and ET, respectively (figure~\ref{fig:3}). However, the sensitivity curves refer to power-law signals, so this comparison should be taken as an order-of-magnitude estimate. Assessing detectability requires the spectral shape of the signal, as illustrated for LISA in~\cite{Fumagalli:LISA,Braglia:LISA,ElGammal:LISA}. Detectability also depends on how well the astrophysical foreground from compact binaries can be subtracted~\cite{LIGOScientific:2026mjf,Babak:2023lro}.

\interlinepenalty=0 \clubpenalty=10000 Switching on the EFT operator at fixed $N_*$
and $\Pz^{(0)}$ (figure~\ref{fig:3}, bottom) shifts the induced peak by
$\pm4.0\%$ in A, $\pm20.7\%$ in B, and $\pm2.2\%$ in C for $s=\pm1$,
while barely moving the peak frequency (e.g.\ from $8.00\,$Hz to
$8.00\pm0.05\,$Hz in C). \clubpenalty=5000 The largest corrections
occur in B, where the EFT operator term in~\eqref{e:4.1} reaches $28\%$
of $\epsilon$ (versus $<5\%$ in A and C) and $|G_T-1|$, $|F_T-1|$
reach $1.3\%$ and $7.8\%$. Taking the larger scalar peak of the two signs
gives $(b/H_1)^4\Pz^{\rm peak}\simeq0.61$, $0.88$, and $0.91$, so all
three benchmarks remain below the perturbativity bound.

\FloatBarrier

\section{Analytic results and the bounds on the scale of the EFT operator}
\label{sec:analytic}

Why does a drop in $H(t)$ produce a peak in $\Pz$? In the slow-roll formula $H^2/(8\pi^2\epsilon\MP^2)$, both a smaller $H$ and a temporary spike in $\epsilon$ would suppress the power. For a sharp drop, however, modes with $H_0\ll k/a_c<b$ and $k/a\gg H_1$ on the second wing remain deep inside the horizon during the transition: rather than freezing while $\epsilon$ is large, they are excited by the rapid variation of $\epsilon(t)$ and exit the horizon only after $\epsilon$ has returned to $\eb$.

\subsection{Amplification of the scalar modes and the induced gravitational-wave peak}
\label{sec:amplification}

To compute the curvature power spectrum across a sharp drop without the EFT operator, we set $\Delta Q=0$ in \eqref{e:4.2} and consider sub-horizon modes ($k/a_c\gg H_0$) while neglecting cosmic expansion over the duration of the feature ($a\simeq a_c$). We introduce the shifted dimensionless time $x=bt-\tfrac12\ln(H_0/H_1)$ and dimensionless wavenumber $q\equiv k/(a_cb)$. Neglecting the slow drift, $H\cosh(bt)=\sqrt{H_0H_1}\cosh x$, which turns \eqref{e:2.8} into the even profile $\epsilon(x)=\eb+\emx\sech^2 x$. Defining $Z^2(x)\equiv\epsilon(x)/\eb=1+\tfrac14 e^L\sech^2 x$ with $L\equiv\ln(4\emx/\eb)$, the mode equation takes the form
\begin{equation}\label{e:5.1}
 \left(Z^2\zeta_k'\right)' + q^2 Z^2\zeta_k=0,
\end{equation}
where primes denote $d/dx$. Because $\epsilon(x)$ departs from $\eb$ over $|x|\lesssim L/2$, neglecting cosmic expansion over the transition duration $L/b$ requires $H_0L/b\ll1$.

On the left wing around $x=-L/2$, setting $y\equiv x+L/2$ reduces the profile to $Z^2\simeq1+e^{2y}$. In this region, the exact solution of \eqref{e:5.1} approaching the incoming positive-frequency mode $\zeta_k\to e^{-iqy}$ as $y\to-\infty$ is given by the Gauss hypergeometric function,
\begin{equation}\label{e:5.2}
 \zeta_k(y)=e^{-iqy}\,{}_2F_1\left(\frac{1-iq-\kappa}{2},\,\frac{1-iq+\kappa}{2};\,1-iq;\,-e^{2y}\right),
 \qquad \kappa\equiv\sqrt{1-q^2},
\end{equation}
for $q<1$. Applying the standard large-argument connection formula for $ {}_2F_1$ (DLMF~\href{https://dlmf.nist.gov/15.8.E2}{15.8.2}) to~\eqref{e:5.2} in the overlap $1\ll y\ll L/2$, the mode splits into two exponentials, $e^{(\kappa-1)y}$ and $e^{-(\kappa+1)y}$. For $\kappa L\gg1$, the decaying branch is negligible by the time the mode reaches $x=0$, leaving
\begin{equation}\label{e:5.3}
 \zeta_k(y)\simeq C(q)\,e^{(\kappa-1)y},\qquad
 C(q)=\frac{\Gamma(1-iq)\,\Gamma(\kappa)}{\Gamma\left(\frac{1-iq+\kappa}{2}\right)^2}.
\end{equation}

Across the central region $|x|\ll L/2$, where $Z^2\simeq\tfrac14e^L\sech^2 x$, the exact solution of $(\sech^2 x\,\zeta_k')'+q^2\sech^2 x\,\zeta_k=0$ that continues $C(q)e^{(\kappa-1)(x+L/2)}$ from $x<0$ is
\begin{equation}\label{e:5.4}
 \zeta_k(x)\simeq 2C(q)\,e^{(\kappa-1)L/2}\,\cosh x\,\frac{\kappa-\tanh x}{1+\kappa}\,e^{\kappa x}.
\end{equation}
Evaluating \eqref{e:5.4} and its derivative at the origin gives
\begin{equation}\label{e:zeta-origin}
 \zeta_k(0)\simeq 2C(q)\,e^{(\kappa-1)L/2}\,\frac{\kappa}{1+\kappa},\qquad
 \zeta_k'(0)\simeq -2C(q)\,e^{(\kappa-1)L/2}\,\frac{q^2}{1+\kappa}.
\end{equation}

Because $Z^2(x)$ is even, $u_k(x)=\zeta_k^*(-x)$ is also a solution and approaches the outgoing positive-frequency wave $e^{-iq(x-L/2)}$ as $x\to+\infty$. Writing $\zeta_k=\alpha_k u_k+\beta_k u_k^*$ and equating the conserved Wronskian $Z^2(u_k\zeta_k'-u_k'\zeta_k)$ as $x\to+\infty$ (where its modulus is $2q|\beta_k|$) to its value at $x=0$ (where $Z^2(0)\simeq\tfrac14 e^L$, $u_k(0)=\zeta_k^*(0)$, and $u_k'(0)=-(\zeta_k'(0))^*$) determines the Bogolyubov coefficient directly:
\begin{equation}\label{e:5.5}
 |\beta_k|=\frac{Z^2(0)\,|\operatorname{Re}[\zeta_k^*(0)\zeta_k'(0)]|}{q}
 \simeq\frac{\kappa q}{(1+\kappa)^2}\,e^{\kappa L}\,|C(q)|^2.
\end{equation}
Here $\zeta_k'(0)\propto-q^2$ vanishes at $q=0$, reflecting the exact constant solution $\zeta_k=\mathrm{const}$; dividing by $q$ therefore leaves $|\beta_k|\propto q$ at small $q$.

Using Euler's reflection identity $\Gamma(1-iq)\Gamma(1+iq)=\pi q/\sinh(\pi q)$ and expanding $\ln\Gamma$ for small $q$ (DLMF~\href{https://dlmf.nist.gov/5.5.E3}{5.5.3} and~\href{https://dlmf.nist.gov/5.7.E3}{5.7.3}), the modulus squared of $C(q)$ becomes
\begin{equation}\label{e:5.6}
 |C(q)|^2=\frac{\pi q}{\sinh(\pi q)}
 \frac{\Gamma(\kappa)^2}{\left|\Gamma\left(\frac{1-iq+\kappa}{2}\right)\right|^4}
 =1-\frac{\pi^2}{12}q^2+O(q^4).
\end{equation}
We now expand $|\beta_k|$ using~\eqref{e:5.5} and~\eqref{e:5.6} for small $q$ while keeping $Lq^2=O(1)$ in the exponent. Since $e^{\kappa L}\simeq(4\emx/\eb)e^{-Lq^2/2}$ and $\kappa/(1+\kappa)^2=1/4+O(q^4)$, the factor of $4$ cancels. Rewriting $|C(q)|^2=\exp\!\left(-\frac{\pi^2}{6}\frac{q^2}{2}+O(q^4)\right)$, we obtain
\begin{equation}\label{e:5.7}
 |\beta_k|\simeq\frac{\emx}{\eb}\,q\,\exp\!\left[-\left(L+\frac{\pi^2}{6}\right)\frac{q^2}{2}\right].
\end{equation}

The term $\pi^2/6$ accounts for the matching coefficient. This is a partial correction in $1/L$. Indeed, at $Lq^2\sim1$ the next term $-Lq^4/8$ in the expansion of $(\kappa-1)L$ is of the same order as $-\pi^2q^2/12$. We keep~\eqref{e:5.7} as a simple Gaussian approximation.

Returning to \eqref{e:4.5} at $c=0$ and eliminating $|\alpha_k|$ via $|\alpha_k|^2-|\beta_k|^2=1$, we express the curvature power spectrum as
\begin{equation}\label{e:5.8}
 \frac{\Pz(k)}{(H_1/H_0)^2\Pz^{(0)}}=1+2|\beta_k|^2
 +2|\beta_k|\sqrt{1+|\beta_k|^2}\,\cos(\arg(\alpha_k\beta_k^*))\,.
\end{equation}
The two \emph{wings} of the drop are the regions on either side of the spike where $\epsilon\simeq2\eb$, and the redshift of $k/a$ between them can change the height of the curvature peak.
For $|\beta_k|\gg1$, the ratio on the left-hand side oscillates with $k$ and reaches $4|\beta_k|^2$ at each peak, twice its phase average. Substituting \eqref{e:5.7} and using $2H_1\emx/H_0=b\Delta H/H_0^2$, we obtain the envelope of the peaks and its maximum at $q=\left(L+\pi^2/6\right)^{-1/2}$:
\begin{equation}\label{e:5.9}
 \Pz^{\rm env}(k)=\left(\frac{b\Delta H}{\eb H_0^2}\right)^2\Pz^{(0)}q^2
 \exp\!\left[-\left(L+\frac{\pi^2}{6}\right)q^2\right],\quad\!
 \Pz^{\rm peak}\simeq\frac{1}{e\left(L+\frac{\pi^2}{6}\right)}
 \left(\frac{b\Delta H}{\eb H_0^2}\right)^2\Pz^{(0)}.
\end{equation}

{
How does expansion during the drop affect the height of the first peak?
Even for $b\gg H_0$, the physical momentum can change appreciably over the
time $L/b$. Moreover, a mode well inside the horizon on the first wing may
already be crossing it on the second. We can account for both effects at
$c=0$ without expanding in $H_0L/b$. Apparently, they are important for obtaining reliable estimates of the peak of the spectrum, as \eqref{e:5.9} does not always provide a result coinciding with numerical computation, see Figure \ref{fig:2}.

The two wings lie at $x=-L/2$ and $x=L/2$, the center of the transition refers to $x=0$. We write $a$ as a function
of $x$, with $a=a_c$ at $t=0$, i.e. at $x=-\tfrac12\ln(H_0/H_1)$.
On each wing the physical momentum $k/a$ enters in units of $b$ and of
the corresponding Hubble rate, $H_0$ or $H_1$. Near the peak we obtain
(appendix~\ref{app:expanding})
\begin{equation*}\tag{5.9a}\label{e:expanding}
\begin{aligned}
 \frac{\Pz(k)}{\Pz^{(0)}}\simeq{}&
 \left(\frac{\emx H_1^2}{\eb q b^2}
 \int_{-\infty}^{\infty}\frac{a}{a_c}\sech^2x\,dx\right)^2 e^{-2D}
 \left[\left(1+\frac{\pi^2 k^2}{8a^2b^2}\right)^2
 +\frac{k^2}{a^2H_0^2}\right]_{x=-L/2}\\
 &\times\left[\left(1+\frac{\pi^2 k^2}{8a^2b^2}\right)\sin\frac{k}{aH_1}
 -\frac{k}{aH_1}\cos\frac{k}{aH_1}\right]_{x=L/2}^{2},
\end{aligned}
\end{equation*}
where
\begin{equation*}\tag{5.9b}\label{e:wingD}
\begin{aligned}
 D={}&\frac{k^2}{2}\left[
 \frac{a^{-2}(-L/2)-a^{-2}(0)}{H_0(2b+H_0)}
 +\frac{a^{-2}(0)-a^{-2}(L/2)}{H_1(2b-H_1)}\right]\\
 &+\frac{\pi^2 k^2}{24b^2}\left[a^{-2}(-L/2)+a^{-2}(L/2)\right].
\end{aligned}
\end{equation*}
For $k/a\ll H_1$ on the second wing the terms linear in $k/(aH_1)$ cancel
and the last bracket is of order $(k/(aH_1))^3$. This suppression is
already important in C, where $k/a\simeq H_1$ on the second wing
at the numerical peak. The estimate applies to the amplified modes with
$k/a(-L/2)\lesssim b$ and loses accuracy near the minima.
\par}

Upon horizon re-entry during radiation domination, two scalar modes near $k_{\rm peak}$ resonantly source gravitational waves near $k=2k_{\rm peak}/\sqrt{3}$ through \eqref{e:4.7}~\cite{Fumagalli:2020nvq,Pi:2020otn}.  Redshifting the induced gravitational waves to today via \eqref{e:4.9} with $g_*=106.75$ and comparing against the lower-plateau primary tensor spectrum during radiation domination $\Om^{\rm prim}\simeq\tfrac23\eb(H_1/H_0)^2\Pz^{(0)}$ yields, for a peak of the width in B,
\begin{equation}\label{e:5.10}
 \left.h^2\Om^{\rm ind}\right|_{\rm peak}\simeq5.3\times10^{-6}
 \left(\Pz^{\rm peak}\right)^2,\qquad
 \left.\frac{\Om^{\rm ind}}{\Om^{\rm prim}}\right|_{\rm peak}
 \simeq\frac{H_0^2\left(\Pz^{\rm peak}\right)^2}{2\eb H_1^2\Pz^{(0)}},
\end{equation}
with $5.3\times10^{-6}$ replaced by $6.0\times10^{-6}$ for the wider peaks in A and C. Thus, at fixed $H_0$, $H_1$, and $\eb$, the induced signal grows as $b^4$ up to logarithmic factors, until cosmic expansion during the drop ($H_0 L/b\sim1$) or back-reaction limits its height.

\subsection{Back-reaction and perturbativity bounds on the signal}

The analytic scaling of section~\ref{sec:amplification} suggests that a sharper drop should always produce a stronger signal, since $\Om^{\rm ind}\propto b^4$ up to logarithms at fixed $H_0$, $H_1$, and $\eb$. Can one amplify the induced gravitational waves indefinitely simply by increasing $b$? Not without disturbing the inflationary background. Exciting sub-horizon scalar modes up to physical momenta $p\sim b$ transfers energy into the fluctuations; once that energy approaches the post-drop inflaton kinetic energy density, $\dot\phi^2/2\simeq\eb H_1^2\MP^2$~\cite{Adshead:2014sga}, back-reaction modifies $\dot H$ appreciably.

To bound the signal from back-reaction, we subtract the vacuum contribution and write the physical momentum at the centre of the drop as $p=k/a_c=bq$. Evaluating the energy density of the excited quanta with the fixed-$a_c$ expression \eqref{e:5.7} for $|\beta_k|$ gives
\begin{equation}\label{e:5.11}
 \rho_{\rm exc}\simeq\int\frac{d^3p}{(2\pi)^3}\,p|\beta_k|^2
 \simeq\frac{b^4}{2\pi^2}\left(\frac{\emx}{\eb}\right)^2
 \int_0^\infty dq\,q^5\exp\!\left[-\left(L+\frac{\pi^2}{6}\right)q^2\right]
 =\frac{b^4(\emx/\eb)^2}{2\pi^2\left(L+\frac{\pi^2}{6}\right)^3},
\end{equation}
where the Gaussian integral is exact. Eliminating $(\emx/\eb)^2$ via \eqref{e:5.9} together with $\Pz^{(0)}=H_0^2/(8\pi^2\eb\MP^2)$, the requirement $\rho_{\rm exc}<\eb H_1^2\MP^2$ gives an estimate of condition (vi) with $\Pz^{\rm peak}\simeq\max_k\Pz^{\rm env}(k)$. Combining this limit with \eqref{e:5.10} for a single dominant peak and a typical value $L+\pi^2/6=10$, we obtain
\begin{equation}\label{e:5.12}
 \frac{e}{\left(L+\frac{\pi^2}{6}\right)^2}\left(\frac{b}{H_1}\right)^4\Pz^{\rm peak}\lesssim1,
 \qquad \left.h^2\Om^{\rm ind}\right|_{\rm peak}\lesssim7\times10^{-3}\left(\frac{H_1}{b}\right)^8.
\end{equation}
A sharper feature therefore yields a weaker allowed signal: at fixed $L$, doubling $b/H_1$ lowers the upper limit on $\Pz^{\rm peak}$ by a factor of $16$ and the limit on $\left.h^2\Om^{\rm ind}\right|_{\rm peak}$ by a factor of $256$.

There are two assumptions behind this result: that a single scalar peak dominates the induced signal, and that cosmic expansion over the duration $L/b$ of the drop can be neglected. First, while the envelope \eqref{e:5.9} fixes the amplitude of the oscillations, the positions of individual peaks are set by the phase accumulated between the drop and horizon exit, which depends on $k/(a_cH_1)$. Numerically, for drops as sharp as benchmark B, the first few peaks lie at $k_n\simeq3.8n\,a_cH_1$ ($n=1,2,\ldots$). Evaluating \eqref{e:5.9} at $q_1=3.8H_1/b$ and $q_2=2q_1$, we find that the second peak overtakes the first when
\begin{equation}\label{e:5.13}
 4\exp\!\left[-3\left(L+\frac{\pi^2}{6}\right)q_1^2\right]>1,
\end{equation}
that is, for $b/H_1$ above about $17$--$19$ according to~\eqref{e:5.13}. Once several peaks contribute, the conversion coefficient in $\left.\Om^{\rm rad}\right|_{\rm peak}$ can significantly decrease, tightening the gravitational-wave bound by roughly a factor of two.

Second, the back-reaction bound \eqref{e:5.12} is an order-of-magnitude estimate. It relies on the fixed-$a_c$ approximation twice---in $|\beta_k|$ and in relating it to $\Pz^{\rm peak}$---and the energy per logarithmic interval peaks at $q^2=3/(L+\pi^2/6)$, above the maximum of $\Pz^{\rm env}$. When $LH_1/b$ is of order unity, cosmic expansion during the drop can suppress the numerical scalar peaks well below the fixed-$a_c$ envelope (dotted curves in figure~\ref{fig:2}). We therefore use the numerical spectra in \eqref{e:4.7} for all three benchmarks. With these numerical peak heights, the left-hand side of \eqref{e:5.12} evaluates to $0.013$, $0.025$, and $0.016$ in A, B, and C, respectively. Integrating the numerical $|\beta_k|^2$ directly at $p=k/a_c$ gives energy fractions $\rho_{\rm exc}/(\eb H_1^2\MP^2)$ of $0.0885$, $0.0206$, and $0.422$, with the largest difference in C where assigning a particle energy at $a_c$ to modes approaching the horizon is only an estimate. For the scan points in section~\ref{sec:allowed} we use the first integral in~\eqref{e:5.11} with the numerical $|\beta_k|^2$. For modes well inside the horizon, this energy density further decreases as $a^{-4}$.

To estimate when scalar self-interactions become important, we use the perturbativity criterion for sharp features~\cite{Fumagalli:2020nvq,Adshead:2014sga,Inomata:2022yte,Cannone:Features},
\begin{equation}\label{e:5.14}
 \left(\frac{\omega}{H_1}\right)^4\Pz^{\rm peak}\lesssim1.
\end{equation}
Identifying $\omega$ with the physical momentum at the maximum of the envelope, $\omega=b/\sqrt{L+\pi^2/6}$, reproduces the parametric scaling of \eqref{e:5.12} up to a factor of $e$. Taking instead the inverse duration of the drop, $\omega=b$, yields $0.598$, $0.798$, and $0.902$ in benchmarks A, B, and C, respectively (table~\ref{tab:1}). All three benchmarks pass this stricter test, though the narrow margin in C makes an explicit calculation of loop corrections particularly interesting.

\subsection{The Gauss-Bonnet coupling as EFT operator and bounds on its scale}\label{sec:eft-peak}

How does the higher order EFT operators modify the curvature peak and the induced gravitational-wave signal, and how large can their effect be? For a sharp drop ($b\gg H_0$) at fixed $c$ and $\emx$, the non-derivative contribution in \eqref{e:4.3} is suppressed by $H/b$, leaving the derivative term as the leading relative correction to the scalar kinetic coefficient $Q$. In the wings of the feature, where $|\dot\epsilon|\simeq2b(\epsilon-\eb)$, this correction reads
\begin{equation}\label{e:5.15}
 \frac{\Delta Q}{\epsilon}\simeq-sc\sqrt{\frac{\eb}{\epsilon}}\,
 \frac{\dot\epsilon}{2b\epsilon},\qquad
 \left|\frac{\Delta Q}{\epsilon}\right|\le\frac{2c}{3\sqrt{3}},
\end{equation}
peaking in the wings while remaining negligible at the centre of the drop. If cosmic expansion is neglected, however, this $O(c)$ term in~\eqref{e:5.15} drops out of the amplification $|\beta_k|$ altogether: $\epsilon(x)$ is even across the transition whereas $\dot\epsilon$ is odd, so reversing time flips the sign of $s$ while replacing the Bogolyubov transformation by its inverse, which preserves $|\beta_k|$ via $|\alpha_k|^2-|\beta_k|^2=1$. In the flat-space limit, the leading operator term therefore alters only the phase of the scalar oscillations, not the height of the envelope.

Cosmic expansion breaks this time-reversal symmetry because a mode reaches the second wing with a smaller physical momentum and a smaller vacuum amplitude ($\propto a^{-1}$) than on the first. Averaging $\Pz$ over its oscillations before integrating \eqref{e:4.7} yields a net linear shift in the induced peak height $\overline{\Omega}_{\rm peak}$ for fast drops ($L\gg1$ and $H_0L/b\ll1$, at fixed $\Pz^{(0)}$ and $\emx$; appendix~\ref{app:gbheight}, eq.~\eqref{eq:induced-response}),
\begin{equation}\label{e:5.16}
 \frac{\overline{\Omega}_{\rm peak}(\Lambda)}{\overline{\Omega}_{\rm peak}(\infty)}
 -1\simeq\frac83(2\ln2-1)\,sc\,\frac{H_0}{b},
\end{equation}
accompanied by a small peak-frequency shift of the same order, with opposite signs for $s=\pm1$. Beyond this asymptotic regime, two effects strengthen the correction. First, the shift in the slow-roll kinetic normalisation $Q$ between $H_0$ and $H_1$ generates a contribution scaling as $sc\,\emx(H_0/b)^2$ (appendix~\ref{app:gbfinite}). Second, for moderately sharp drops ($H_0L/b\sim1$), the phase shift of the first few scalar peaks modifies the resonant induced peak directly, again giving a background-dependent shift scaling roughly as $sc\,(H_0/b)^2$.

A central conclusion of this analysis is that the standard two-derivative prediction for the scalar-induced gravitational-wave peak is stable against leading higher-derivative EFT corrections. Once the UV cutoff satisfies $\Lambda_{\rm UV}\ge3b$, generic higher-derivative operators such as $(\partial\phi)^4$ are suppressed by powers of $b/\Lambda_{\rm UV}$ or $\dot\phi/(\MP\Lambda_{\rm UV})$. Within a consistent EFT the corrections can induce at most a modest fractional shift of the induced peak rather than an order-of-magnitude modification, even if the UV cutoff is chosen to be low. This robustness is enforced by three independent restrictions:
\begin{itemize}
\item[$\bullet$] \textbf{Symmetry suppression and background realisability:} because time-reversal symmetry cancels the flat-space effect, every contribution to the peak height carries at least one power of $H_0/b$, while requiring a non-negative inflaton potential ($V\ge0$, condition (ii)) caps $\emx$ and prevents the subleading $\emx(H_0/b)^2$ term from growing arbitrarily large.

\item[$\bullet$] \textbf{Perturbativity and stability:} by \eqref{e:4.4}, $c=(\Lambda_{c=1}/\Lambda)^3$; keeping the linear expansion reliable and omitted EFT operators subleading restricts $c$ to remain below order unity (condition (iv)), i.e.\ $\Lambda\gtrsim\Lambda_{c=1}$. Stability ($Q>0$, condition (iii)) requires only $\Delta Q/\epsilon>-1$.

\item[$\bullet$] \textbf{Causality and EFT validity:} requiring an EFT cutoff well above the feature scale ($\Lambda_{\rm UV}\ge3b$, condition (v)) that respects the flat-space dispersion bound \eqref{e:2.3} imposes a separate lower limit on $\Lambda$.
\end{itemize}

Evaluating these two scale conditions (at $\Lambda_{\rm UV}=3b$ and $m_{\rm IR}=H_0$) yields
\begin{equation}\label{e:5.17}
 \Lambda_{c=1}\equiv\left[64\pi\MP^2 b\left(\Pz^{(0)}\frac{H_1}{H_0}\right)^{1/2}\right]^{1/3},
 \qquad \Lambda\ge\left[\frac{72\MP b^2}{(7.16\ln(3b/H_0))^{1/2}}\right]^{1/3}.
\end{equation}
Because the causality lower bound in~\eqref{e:5.17} grows faster with $b$ ($\propto b^{2/3}$, up to a logarithm) than $\Lambda_{c=1}$ ($\propto b^{1/3}$), causality automatically forces $\Lambda\gg\Lambda_{c=1}$ at high transition rates and drives $c$ well below unity. The two-derivative scalar-induced prediction therefore remains quantitatively intact across almost the entire allowed parameter space---especially for shallow drops (small $\emx$, as in A and C) and very sharp transitions. Noticeable shifts due to the EFT operator arise only in a narrow corner of deep, moderately sharp drops (large $\emx$ and moderate $b/H_0$, as in benchmark B) with $\Lambda$ close to $\Lambda_{c=1}$, where expansion suppression is mild and causality still permits $c$ near unity.

Even in that corner, the modest shifts in peak height and frequency are largely degenerate with small variations of the background feature parameters. Adjusting $\eb$ or the drop depth $\Delta H$ (and hence $\emx$) rescales the peak amplitude directly while affecting its width only logarithmically through $L$, and varying $b$ shifts the amplitude, width, and peak frequency simultaneously. At fixed background and $g_*$, changing $N_*$ only rescales frequencies by $e^{-\Delta N_*}$. In principle, the EFT operator breaks this degeneracy by imprinting a phase-shifted oscillatory modulation on the lower plateau of the primary tensor spectrum~\eqref{e:3.20} and by slightly tilting the momentum dependence and oscillation phase of the scalar spectrum (appendix~\ref{app:gbheight}). In practice, however, the primary tensor signal lies far below both the induced peak and planned detector sensitivities, while the secondary distortion of the induced spectrum is subleading. This means that the observable scalar-induced gravitational-wave peak is insensitive to leading higher-derivative EFT corrections.

\section{Constraints on the feature and the allowed range of parameters}
\label{sec:allowed}

Having derived the analytic signal and the individual bounds from back-reaction, perturbativity, and the EFT operator in section~\ref{sec:analytic}, we now combine all consistency conditions of section~\ref{sec:setup} to determine the maximum achievable gravitational-wave signal and the viable region of the $(b,\Lambda_{\rm UV})$ plane.

\subsection{Background realisability, consistency conditions, and causality}

At zeroth order in the EFT operator, the inflaton potential is $V=\MP^2H^2(3-\epsilon)$, so requiring $V\geq0$ throughout the drop imposes $\emx\leq3$ (we adopt the slightly stricter margin $\emx\leq2.5$ in our scan, see table~\ref{tab:2}). Solving eq.~\eqref{e:2.8} for the post-drop Hubble rate $H_1$ and the effective transition rate $b/H_1$ gives
\begin{equation}\label{e:6.1}
 \frac{H_1}{H_0}=\frac{1}{1+2\emx H_0/b},\qquad
 \frac{b}{H_1}=\frac{b}{H_0}+2\emx.
\end{equation}
At fixed $\emx$, a sharper drop must therefore be shallower. This trade-off motivates benchmarks A and C in table~\ref{tab:1}. Combining a moderate ratio $b/H_0$ with a small drop depth keeps $b/H_1$ small---relaxing the perturbativity bound~\eqref{e:5.14}---while still generating a large curvature peak through a small $\eb$. Table~\ref{tab:2} collects all consistency conditions imposed on the parameter space.

\begin{table}[!htb]
\centering\footnotesize\setlength{\tabcolsep}{4pt}
\begin{tabular}{@{}lll@{}}
\toprule
Condition & Requirement or estimate & Origin\\
\midrule
(i) CMB & $H_0\le4.5\times10^{13}\,$GeV & Tensor bound\\
(ii) $V\ge0$ & $b\,\Delta H\le6H_0H_1$ (we take $5H_0H_1$) & Background\\
(iii) Stability & $G_T,F_T>0$ and positive bracket $Q$ in \eqref{e:4.1} & Mode equations\\
(iv) EFT operator & Subleading shifts of $Q$, $G_T$, $F_T$, and the peak & First-order expansion\\
(v) EFT and causality & $3b\le\Lambda_{\rm UV}$ with~\eqref{e:2.3} & Range of the EFT\\
(vi) Back-reaction & $\rho_{\rm exc}<\eb H_1^2\MP^2$ from~\eqref{e:5.11} & Energy in fluctuations\\
\phantom{(vi) }Self-interactions & $(b/H_1)^4\Pz^{\rm peak}\lesssim1$ from~\eqref{e:5.14} & Perturbativity at $\omega=b$\\
(vii) PBHs & $\Pz^{\rm peak}\le(0.6$--$1.2)\times10^{-2}$ & Abundance\\
(vii) LVK & $h^2\Om\le1.3\times10^{-9}$ at $20$--$56\,$Hz & Flat spectrum\\
\bottomrule
\end{tabular}
\caption{Consistency conditions of section~\ref{sec:setup}. Here $Q$ is the first bracket in~\eqref{e:4.1}, and in (vi)
we integrate the numerical $|\beta_k|^2$ at $c=0$. The PBH bound assumes Gaussian perturbations and depends on the
scale and width of the peak.}
\label{tab:2}
\end{table}

\subsection{Upper bounds on the curvature peak and the induced signal}

Without the EFT operator ($c=0$) and before imposing~\eqref{e:5.14}, three independent limits from table~\ref{tab:2} cap the curvature peak $\Pz^{\rm peak}$. These are back-reaction estimated from~\eqref{e:5.12} (evaluated at $L+\pi^2/6=10$), a non-negative potential ($\emx\leq3$) in~\eqref{e:5.9}, and primordial black hole (PBH) abundance. Together, they give the fixed-$a_c$ estimate
\begin{equation}\label{eq:fixed-peak}
 \Pz^{\rm peak}\lesssim\min\left[
 37\left(\frac{H_1}{b}\right)^4,\;
 \frac{13}{L+\pi^2/6}\left(\frac{H_1}{H_0}\right)^2\frac{\Pz^{(0)}}{\eb^2},\;
 (0.6\mbox{--}1.2)\times10^{-2}\right].
\end{equation}
As shown in section~\ref{sec:analytic}, however, neglecting cosmic expansion during the drop significantly overestimates the peak height in A and C, but underestimates it by about $19\%$ in B. To see how expansion modifies the perturbativity and back-reaction limits, we first express both conditions directly in terms of the Bogolyubov coefficients at $c=0$. Requiring scalar self-interactions to remain perturbative at $\omega=b$ (the inverse duration of the drop) turns~\eqref{e:5.14}, via~\eqref{e:4.5}, into
\begin{subequations}
\begin{equation}\label{eq:pert-beta}
 \left(\frac{b}{H_1}\right)^4\Pz^{\rm peak}
 =\frac{b^4}{8\pi^2\eb H_1^2\MP^2}\max_k|\alpha_k+\beta_k|^2\leq1.
\end{equation}
Meanwhile, by~\eqref{e:5.11}, the back-reaction condition~(vi) on the energy density of excited modes reads
\begin{equation}\label{eq:energy-beta}
 \frac{\rho_{\rm exc}}{\eb H_1^2\MP^2}
 \simeq\frac{b^4}{2\pi^2\eb H_1^2\MP^2}
 \int_0^\infty dq\,q^3|\beta_k|^2<1,\qquad k=q a_c b.
\end{equation}
\end{subequations}
At a peak of constructive interference with $|\beta_k|\gg1$, the Bogolyubov coefficients satisfy $|\alpha_k+\beta_k|^2\simeq4|\beta_k|^2$ by~\eqref{e:5.8}, and for a single dominant peak eq.~\eqref{e:5.10} converts each scalar bound into an estimate of the induced gravitational-wave signal today.

\begin{figure}[!htb]\centering
\includegraphics[width=.99\linewidth,keepaspectratio]{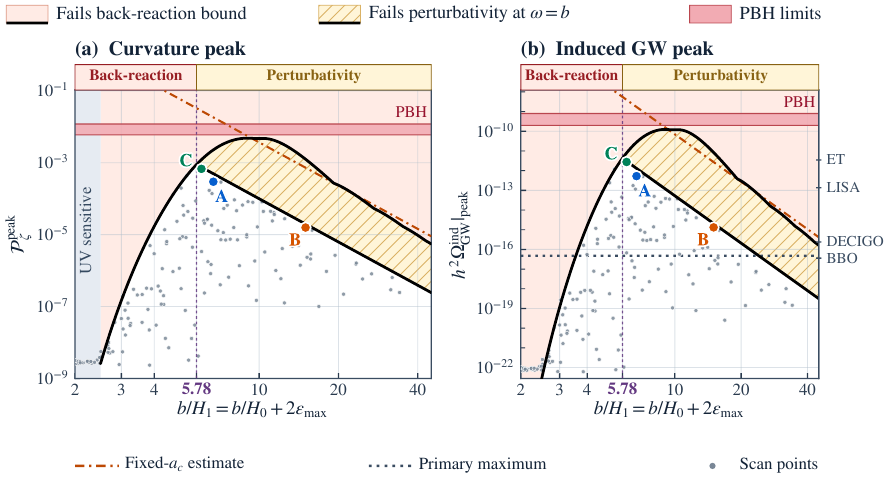}
\caption{Analytical bounds on the curvature and induced gravitational-wave peaks for $b/H_1>2$. We take $c=0$, $\Pz^{(0)}=A_s$, $b/H_0\ge1$ and $10^{-5}\le\emx\le2.5$. In each panel the vertical dotted line marks $b/H_1\simeq5.78$. The solid curve to its left and the upper branch to its right give the two-wing back-reaction bound~\eqref{eq:wingenergy}, extrapolated where $k/a(-L/2)>b$. The lower branch gives the perturbativity bound~\eqref{eq:wingbound} at $\omega=b$. In the grey strip marked ``UV sensitive'', the back-reaction bound depends on the high-momentum tail of $q^3|\beta_k|^2$ in~\eqref{eq:wingenergy}, where the two-wing estimate loses accuracy. The dash-dotted curves show~\eqref{e:5.12} for $L+\pi^2/6=10$. In (b) we use~\eqref{e:5.10} for a single peak of the width in B, giving~\eqref{eq:winginduced}. The horizontal band labelled PBH spans the scale-dependent upper limits from PBH abundance in section~2. Grey points pass both numerical tests. The points labelled A, B and C show the benchmarks of table~\ref{tab:1}, including B at $\Pz^{(0)}\simeq0.35\,A_s$. The horizontal dotted line gives the largest primary signal. Ticks on the right mark the minimum detector sensitivities (one year for ET).}
\label{fig:4}
\end{figure}

For a CMB-normalised initial spectrum ($\Pz^{(0)}=A_s$), substituting the two-wing expression~\eqref{eq:wingbeta} from appendix~\ref{app:expanding} into the back-reaction integral~\eqref{eq:energy-beta} yields
\begin{subequations}
\begin{equation}\label{eq:wingenergy}
\begin{aligned}
 &\frac{\rho_{\rm exc}}{\eb H_1^2\MP^2}\simeq
 A_s\left(\frac{\emx}{\eb}\int_{-\infty}^\infty\frac{a}{a_c}\sech^2x\,dx\right)^2\!
 \int_0^\infty dq\,q\,e^{-2D}\\
 &\quad\times\left[\left(1+\frac{\pi^2 k^2}{8a^2b^2}\right)^2+\frac{k^2}{a^2H_0^2}\right]_{x=-L/2}
 \left[\left(1+\frac{\pi^2 k^2}{8a^2b^2}\right)^2+\frac{k^2}{a^2H_1^2}\right]_{x=L/2}\leq1.
\end{aligned}
\end{equation}
At fixed spectral shape, the common normalisation cancels between the peak power and the excited-mode energy density in~\eqref{eq:pert-beta} and~\eqref{eq:energy-beta}, leaving
\begin{equation}\label{eq:wingbound}
 \Pz^{\rm peak}\leq\min\!\left(\Pz^{\rm pert},\Pz^{\rm br}\right),\quad
 \Pz^{\rm pert}=\left(\frac{H_1}{b}\right)^4,\quad
 \Pz^{\rm br}=\left(\frac{H_1}{b}\right)^4
 \frac{\max_k|\alpha_k+\beta_k|^2}{4\int_0^\infty dq\,q^3|\beta_k|^2}.
\end{equation}
We evaluate the numerator of $\Pz^{\rm br}$ using~\eqref{e:4.5} and~\eqref{e:expanding}, retaining the relative phase, and the denominator using~\eqref{eq:wingbeta}. At each fixed $b/H_1$, we then maximise~\eqref{e:expanding} over $\emx$ and $\eb$ subject to~\eqref{eq:wingenergy}.

To obtain figure~\ref{fig:4}(b), we apply the conversion~\eqref{e:5.10} to each curve in figure~\ref{fig:4}(a). For a single dominant peak of the width in benchmark B, squaring the perturbativity bound $\Pz^{\rm peak}\leq(H_1/b)^4$ gives
\begin{equation}\label{eq:winginduced}
 h^2\Om^{\rm ind}\big|_{\rm peak}\simeq
 5.3\times10^{-6}\big(\Pz^{\rm peak}\big)^2
 \leq 5.3\times10^{-6}\left(\frac{H_1}{b}\right)^8.
\end{equation}
\end{subequations}

Back-reaction alone allows $\Pz^{\rm peak}\simeq4.85\times10^{-3}$ near $b/H_1\simeq9$, already below the PBH limit in table~\ref{tab:2}. Once perturbativity is imposed, both peaks reach their maximum where the two bounds coincide, at $b/H_1\simeq5.78$, yielding $\Pz^{\rm peak}\simeq8.9\times10^{-4}$ and $h^2\Om^{\rm ind}|_{\rm peak}\simeq4.2\times10^{-12}$. For comparison, maximising the two peaks separately using the numerical mode functions in~\eqref{e:5.11} and the full integral~\eqref{e:4.7} gives $9.11\times10^{-4}$ and $5.03\times10^{-12}$, respectively. Finally, because the $V\geq0$ bound in~\eqref{eq:fixed-peak} depends on $H_0$ through $\eb$ and varies across the scan, we enforce the slightly stronger condition $\emx\leq2.5$ directly on each background.

\subsection{Allowed parameter space}

\begin{figure}[!htb]\centering
\includegraphics[width=.94\linewidth,keepaspectratio]{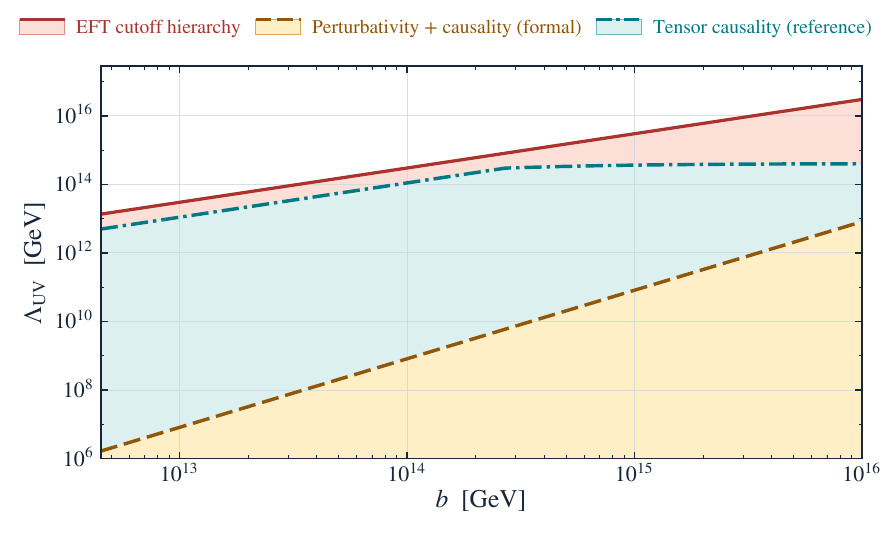}
\caption{Bounds on the EFT cutoff as a function of the transition rate $b$ using~\eqref{e:2.4}. The entire shaded region lies below $\Lambda_{\rm UV}=3b$ (solid line). The dashed curve shows the formal estimate~\eqref{eq:combined-scale} from scalar perturbativity and flat-space causality. The dash-dotted curve gives the tensor time-advance estimate~\eqref{eq:tensor-scale} for the reference background.}
\label{fig:5}
\end{figure}

How low can the EFT cutoff $\Lambda_{\rm UV}$ be for a given transition rate $b$? Condition~(v) imposes the cutoff hierarchy $\Lambda_{\rm UV}\geq3b$. To compare this directly with the causality bounds in figure~\ref{fig:5}, we express $\Lambda$ in terms of $\Lambda_{\rm UV}$ via the gravitational-strength estimate~\eqref{e:2.4}, setting $\Lambda^3\simeq4\MP\Lambda_{\rm UV}^2$.

First, we combine scalar perturbativity with flat-space causality. For an enhanced peak ($\Pz^{\rm peak}\geq\Pz^{(0)}$), setting the physical angular frequency in~\eqref{e:5.14} to the inverse duration of the drop, $\omega=b$, and using~\eqref{e:2.10} yields a lower bound on $H_0$,
\begin{equation}\label{eq:peak-floor}
 \frac{H_0^2}{8\pi^2\eb\MP^2}\leq\Pz^{\rm peak}
 \leq\left(\frac{H_1}{b}\right)^4\ \Longrightarrow\ 
 H_0\geq\frac{b^2}{2\sqrt{2}\,\pi\MP\sqrt{\eb}}\left(\frac{H_0}{H_1}\right)^2
 \geq\frac{b^2}{2\sqrt{2}\,\pi\MP}.
\end{equation}
In the last inequality we used only $H_1\leq H_0$ and $\eb\leq1$ (where, as in section~\ref{sec:scalar}, $\eb$ denotes $Q(H_0)$ when the EFT operator is present). Substituting~\eqref{e:2.4} into the flat-space causality bound~\eqref{e:2.3} with $m_{\rm IR}=H_0$ and applying~\eqref{eq:peak-floor} gives
\begin{equation}\label{eq:combined-scale}
 \ln\frac{\Lambda_{\rm UV}}{H_0}\geq\frac{4}{7.16}
 \quad\Longrightarrow\quad
 \Lambda_{\rm UV}\geq\frac{e^{4/7.16}b^2}{2\sqrt{2}\,\pi\MP}
 \simeq 0.20\,\frac{b^2}{\MP}.
\end{equation}
As noted in figure~\ref{fig:5}, this dashed amber curve is only a formal extrapolation. At saturation the logarithm equals $0.56$, well outside the range tested in the derivation of~\eqref{e:2.3}.

Second, we check background causality for tensor modes by evaluating the time-advance bound~\eqref{e:3.26} at the cutoff momentum $k/a(t_1)=\Lambda_{\rm UV}$. Under the same matching $\Lambda^3\simeq4\MP\Lambda_{\rm UV}^2$, a sufficient condition for the time advance to remain unresolvable is
\begin{equation}\label{eq:tensor-scale}
 k|\Delta\tau|\leq\frac{4\sqrt{b\,\Delta H}}{\Lambda_{\rm UV}}\leq1\quad\Longrightarrow\quad \Lambda_{\rm UV}\geq4\sqrt{b\,\Delta H}.
\end{equation}
For the reference background plotted as the dash-dotted curve in figure~\ref{fig:5}, we take $H_0=\min(b/6,4.5\times10^{13}\,\mathrm{GeV})$ and $\emx=2.5$. By~\eqref{e:6.1}, $H_1=H_0/(1+5H_0/b)$, which gives $4\sqrt{b\,\Delta H}=4\sqrt{5H_0H_1}\leq4\sqrt{5/66}\,b\simeq1.10\,b$. Thus, for gravitational-strength matching, the cutoff hierarchy $\Lambda_{\rm UV}\geq3b$ is the strongest of the three conditions throughout figure~\ref{fig:5}.

\section{Conclusions}\label{sec:concl}

Can a sudden drop in the Hubble rate during inflation generate an observable gravitational-wave background within a consistent effective field theory (EFT), and how sensitive is that prediction to higher-derivative physics?
In single-field or effectively single-field inflation with the EFT operator $\phi\GB$ treated at first order, both the tensor and scalar perturbation equations depend on $H(t)$ alone.
The drop steps down the primary tensor spectrum by $(H_1/H_0)^2$, while the accompanying spike in the slow-roll parameter $\epsilon(t)$ excites sub-horizon curvature modes into a narrow peak.
Even a sub-percent drop in $H$ can amplify $\epsilon$ by several orders of magnitude, as in benchmark C.
Across benchmarks A, B, and C, the resulting scalar-induced gravitational waves far exceed the primary tensor signal and reach the projected sensitivities of LISA, DECIGO, and the Einstein Telescope (ET), provided astrophysical foregrounds can be subtracted.

Sharpening the feature does not boost this signal without limit.
Because $\epsilon(t)$ stays elevated over the time $L/b$ between the two wings of the drop, cosmic expansion suppresses the scalar peak once $H_0L/b\sim1$. Accounting for expansion across both wings of the feature makes our analytic estimate accurate within $9\%$ of the numerical peaks.
In our scan of profiles with a CMB-normalised initial spectrum ($\Pz^{(0)}=A_s$), $b/H_0\geq1$, and the EFT operator switched off, requiring the excited-mode energy density to remain below the post-drop inflaton kinetic energy bounds the largest peaks to
\begin{equation}\label{e:7.1}
 \Pz^{\rm peak}\simeq4.8\times10^{-3},\qquad
 \left.h^2\Om^{\rm ind}\right|_{\rm peak}\simeq1.4\times10^{-10}.
\end{equation}
 The scalar peak in~\eqref{e:7.1} lies below the primordial black hole (PBH) limits in table~\ref{tab:2}. The PBH limits depend separately on the peak shape and the collapse threshold~\cite{Musco:2020jjb,Gow:2020bzo,Musco:Shape,Germani:Threshold}.
Imposing perturbative control over scalar self-interactions at the feature scale $\omega=b$ is stricter still: the back-reaction and perturbativity bounds meet near $b/H_1\simeq5.8$, lowering the maximal peaks in our numerical scan to $\Pz^{\rm peak}\simeq9.1\times10^{-4}$ and $\left.h^2\Om^{\rm ind}\right|_{\rm peak}\simeq5.0\times10^{-12}$.
All three computed benchmarks pass both tests, however, fixing the numerical prefactor in the perturbativity bound requires a loop calculation for this profile (see~\cite{Inomata:2022yte,Kristiano:2022maq,Braglia:ScaleDependent,Fumagalli:Rescattering} for related calculations). Our results support the conclusion that large peaks in the scalar spectrum (in particular, relevant for the PBH dark matter parameter space) cannot be obtained with reliable perturbative computations in a causal EFT in a broad class of inflationary models well-approximated by the single-field inflation~\cite{CarrilloGonzalez:2025fqq,Inomata:2022yte,Kristiano:2022maq,Caravano:Butterfly,Kristiano:SharpSmooth,Firouzjahi:HigherLoops}. However, potentially observable gravitational wave signals can still be obtained with perturbative methods in single-field inflation. The larger scalar peaks are possible only in multifield models which have features that do not allow to reduce them to single-field dynamics.

A central result of our analysis is that the standard two-derivative prediction for scalar-induced gravitational waves is robust against leading EFT corrections.
Requiring a causal UV cutoff $\Lambda_{\rm UV}\geq3b$ forces the EFT operator scale $\Lambda$ to grow faster with $b$ ($\propto b^{2/3}$, up to a logarithm) than the linear-order scale $\Lambda_{c=1}\propto b^{1/3}$, automatically suppressing the coupling $c$ at high transition rates.
Under gravitational-strength matching, the cutoff hierarchy $\Lambda_{\rm UV}\geq3b$ also proves tighter than the graviton time-advance and formal scalar causality bounds across the $(b,\Lambda_{\rm UV})$ plane.

We found that the correction from the Gauss-Bonnet EFT operator is at most $21\%$ across our benchmarks---an effect largely degenerate with small changes in the background parameters. Even having the cutoff scale well below the Planck mass cannot amplify its effect on inflationary spectrum. The small corrections from EFT operators during inflation differs from their significant role fo gravitational wave production during reheating. Our calculation works to first order in $\phi\GB$, the impact of higher-order insertions and independent higher-derivative operators is left for future studies. In particular, extra EFT couplings between scalar and tensor modes can generate larger gravitational wave peaks from relatively small scalar peaks. We leave a complete analysis of such possibilities for future study.

We also clarified when the Hubble history $H(t)$ alone suffices to predict the gravitational-wave signal in multi-field inflation.
Without higher-derivative operators, $H(t)$ always fixes the primary tensor spectrum exactly.
For curvature perturbations and induced gravitational waves, however, the single-field reduction holds only when the field governing $H(t)$ also carries $\zeta$.
When orthogonal fluctuations are much heavier than the transition rate, as in the curved-valley model of appendix~\ref{app:valley}, the single-field reduction matches the two-field induced peak to better than $0.06\%$.
Conversely, in the two-stage model of appendix~\ref{app:stages}~\cite{Wang:2024vfv}, a light second field carries negligible kinetic energy during the drop before its independent isocurvature fluctuations convert into the late-time curvature perturbation; there, $H(t)$ still determines the primary tensor spectrum at $c=0$, while the single-field reduction misses the induced peak by more than thirteen orders of magnitude.

Summarizing, our study shows that a sudden drop in the Hubble rate during inflation can produce scalar-induced gravitational waves within the projected reach of future detectors while satisfying the bounds from back-reaction and perturbativity.
Small changes in the background can mimic the leading Gauss--Bonnet correction, making it difficult to infer the coupling from the peak amplitude alone.
If an independent light field generates the final curvature perturbation, predicting the induced signal also requires information beyond the Hubble history $H(t)$.

\FloatBarrier

\begin{acknowledgments}
A.~T. is grateful to Jiaxin Cheng, Laurent Freidel, Pulkit Ghoderao, Andrey Shkerin, Kristiano Jason for valuable motivating discussions on the role of the EFT operators in inflationary cosmology. A.~T. also thanks the Munich Institute for Astro-, Particle and BioPhysics (MIAPbP) for its hospitality during the summer 2026 programme \emph{Primordial Cosmology: Novel Perspectives from Scattering Amplitudes, Holography and the Bootstrap}, where the part of this work was done.
A.~T. acknowledges support from the National Natural Science Foundation of China (NSFC) under Grant No.~12547104 and 12505091 and from the Zhejiang Provincial Natural Science Foundation of China under Grant No.~Z-YC-QN-s17p-000738.
AI tools helped us to identify the dominant contributions and formulate a reliable analytical estimate of the peak in the scalar curvature perturbation.
\end{acknowledgments}

\appendix

\begingroup
\setlength{\abovedisplayskip}{7pt plus 2pt minus 4pt}
\setlength{\belowdisplayskip}{7pt plus 2pt minus 4pt}
\setlength{\abovedisplayshortskip}{3pt plus 2pt}
\setlength{\belowdisplayshortskip}{5pt plus 2pt minus 2pt}
\setlength{\intextsep}{7pt plus 2pt minus 2pt}
\section{When does the Hubble rate determine the spectra?}
\label{app:twofield}

Suppose $H(t)$ is known across a sharp transition in a two-field inflationary model. Without
the EFT operator, $H(t)$ fixes the primary tensor spectrum exactly for a given initial state because
the tensor mode equation,
\begin{equation}\label{e:A.1}
 \ddot h_k+3H\dot h_k+\frac{k^2}{a^2}h_k=0
\end{equation}
depends on no other background quantity. Does $H(t)$ also determine the curvature spectrum
and the resulting scalar-induced gravitational waves? Below we test this single-field
reduction on two contrasting two-field models---one with a heavy orthogonal field and one
with a light second field that drives a subsequent stage of inflation. Throughout this appendix
we set $\MP=1$ and omit the EFT operator.

\subsection{A Hubble drop along a curved trajectory}
\label{app:valley}

In orbital inflation the trajectory follows an angular direction at fixed radius~\cite{Achucarro:Orbital,Achucarro:Welling}.
Consider two canonical scalar fields in polar coordinates~\cite{Chen:2009we,Achucarro:2010da},
\begin{equation}\label{e:A.2}
 S=\int d^4x\sqrt{-g}\left[\frac R2-\frac{(\partial r)^2}{2}
 -\frac{r^2}{2}(\partial\theta)^2-V\right],\qquad
 V=U(r_0\theta)+\frac{m_r^2}{2}(r-r_0)^2.
\end{equation}
In the limit $m_r\to\infty$ of~\eqref{e:A.2}, the field follows the circle $r=r_0$ with arc length $\phi=r_0\theta$. Choosing $U(\phi)$
so that this constrained trajectory reproduces the profile $H_{\tanh}(t)$ of eqs.~\eqref{e:1.1} and~\eqref{e:2.8} fixes
\begin{equation}\label{e:A.3}
 \phi(t)=\int_0^t\sqrt{-2\dot H_{\tanh}(t')}\,dt',\qquad
 U(\phi(t))=3H_{\tanh}^2(t)+\dot H_{\tanh}(t).
\end{equation}
Keeping the same $U(\phi)$ as in~\eqref{e:A.3} at finite $m_r$, the background obeys
\begin{align}
 \ddot r+3H\dot r+m_r^2(r-r_0)&=r\dot\theta^2,\qquad
 \frac{d}{dt}\left(a^3r^2\dot\theta\right)=-a^3r_0U_{,\phi},\label{e:A.4}\\
 3H^2&=V+\frac12\left(\dot r^2+r^2\dot\theta^2\right),\qquad
 -2\dot H=\dot r^2+r^2\dot\theta^2.\label{e:A.5}
\end{align}
Centrifugal force in~\eqref{e:A.4} shifts the field radially by $(r-r_0)/r_0\simeq\dot\theta^2/m_r^2$, provided $\dot\theta$ varies slowly on
the time scale $m_r^{-1}$; decoupling therefore requires comparing $m_r$ with the transition rate $b$ as
well as with $H$ from~\eqref{e:A.5}~\cite{Cespedes:2012hu,Achucarro:Adiabaticity}. A heavy transverse field can still reduce the sound speed if the turn is sufficiently rapid~\cite{Achucarro:Heavy}. Testing benchmarks B and C with $r_0=10$ and $m_r=10b$ keeps the radial
displacement negligible and reproduces $H_{\tanh}(t)$ to within parts in $10^6$ (figure~\ref{fig:6}).

\begin{figure}[!htb]
\centering
\includegraphics[width=.92\linewidth,keepaspectratio]{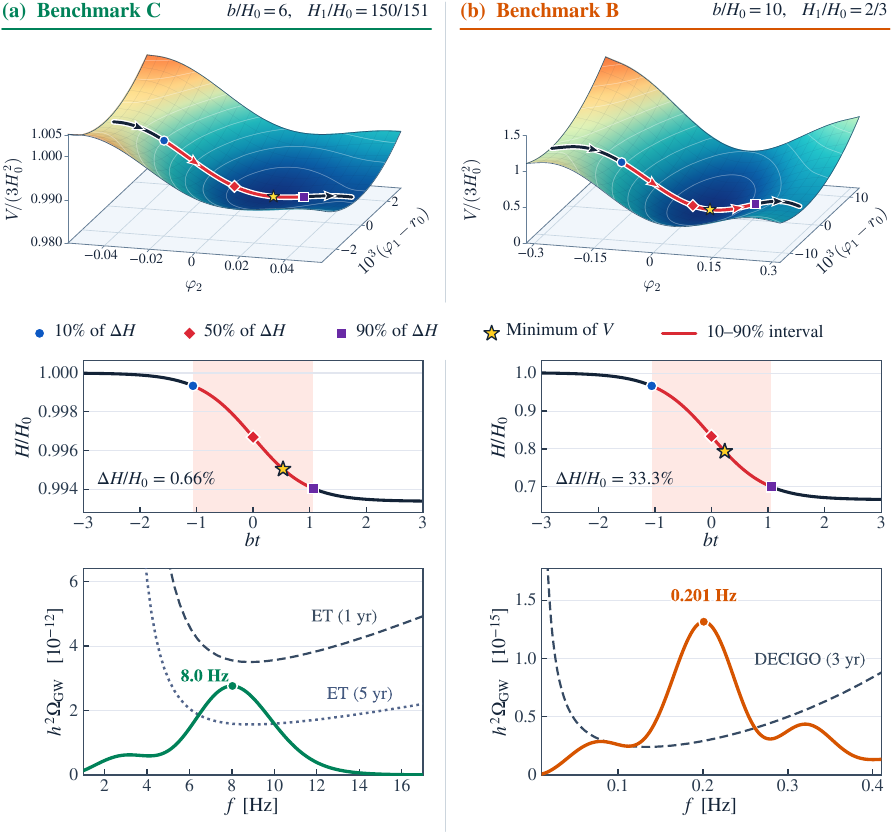}
\caption{The markers identify the same instants along the trajectory (top) and during the Hubble drop (middle) for $r_0=10$ and $m_r=10b$. The star marks the minimum of $V$ along the path. The solid curves below give the induced spectra at $c=0$ from figure~\ref{fig:3}. The peak in C lies between the one- and five-year ET curves, while that in B lies above the three-year DECIGO curve. These power-law-integrated sensitivities serve only as a guide for peaked spectra.}
\label{fig:6}
\end{figure}

On spatially flat slices, the Cartesian field perturbations $Q_i$ of $\varphi_i=(r\cos\theta,r\sin\theta)$ obey
the coupled linear system~\cite{Gordon:2000hv,Gong:MultiField}
\begin{equation}\label{e:A.7}
 \ddot Q_i+3H\dot Q_i+\frac{k^2}{a^2}Q_i+
 \left[V_{,ij}-\frac{1}{a^3}\frac{d}{dt}
 \left(\frac{a^3}{H}\dot\varphi_i\dot\varphi_j\right)\right]Q_j=0.
\end{equation}
We evolve two independent Bunch--Davies modes ($\alpha=1,2$), initialised along (adiabatic) and
orthogonal to (isocurvature) the circular trajectory, and project onto the background velocity
after horizon exit:
\begin{equation}\label{e:A.9}
 \zeta_k^{(\alpha)}=-H\frac{\sum_i\dot\varphi_i Q_{i,k}^{(\alpha)}}{\sum_i\dot\varphi_i^2},
 \qquad \Pz(k)=\frac{k^3}{2\pi^2}\sum_{\alpha=1}^2|\zeta_k^{(\alpha)}|^2.
\end{equation}
We compare this result against the single-field equation $\frac{d}{dt}(a^3\epsilon\dot\zeta_k)=-a\epsilon k^2\zeta_k$ driven by $H_{\tanh}(t)$,
normalising both to $(H_1/H_0)^2\Pz^{(0)}$ as in eq.~\eqref{e:4.5}.

In this setup, the full two-field evolution~\eqref{e:A.7} automatically tracks any transient coupling
between the transverse (isocurvature) mode and the adiabatic mode during the turn and
Hubble drop, folding any resulting conversion into the late-time $\Pz(k)$ of eq.~\eqref{e:A.9}. Because
the radial direction is heavy ($m_r=10b\gg H$), the orthogonal isocurvature fluctuations are
neither strongly excited during the drop nor sustained afterward; they decay rapidly after
horizon exit and vanish well before reheating. Accordingly, when evaluating the radiation-era induced gravitational waves,
\begin{equation}\label{e:A.10}
 \begin{split}
 h^2\Om^{\rm ind}(f)&=\frac{1.62\times10^{-5}}{6}
 \int_0^\infty dv\int_{|1-v|}^{1+v}du\,
 K(u,v)\Pz(ku)\Pz(kv),\\
 K(u,v)&=\left[\frac{4v^2-(1+v^2-u^2)^2}{4uv}\right]^2 I^2(u,v),
 \end{split}
\end{equation}
we feed only the final adiabatic curvature spectrum $\Pz(k)$ into the standard adiabatic kernel
(with $g_*=106.75$). No separate post-inflationary isocurvature perturbation spectrum enters
the gravitational-wave source because no surviving isocurvature mode remains after inflation.

\begin{figure}[!htb]\centering
\refstepcounter{figure}\label{fig:7}
\includegraphics[width=.96\linewidth,keepaspectratio]{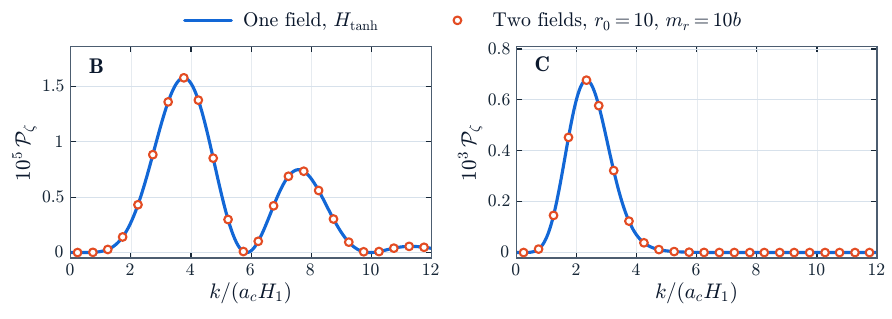}
\par\medskip
\includegraphics[width=.96\linewidth,keepaspectratio]{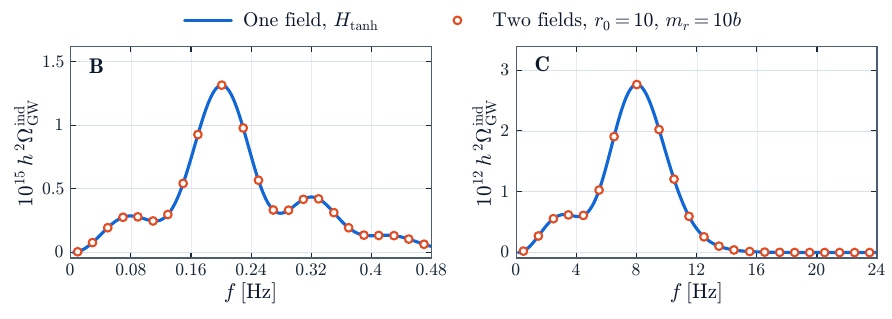}
\renewcommand{\figurename}{Figures~\ref*{fig:7} and}
\caption{Curvature spectra (figure~\ref{fig:7}) and induced gravitational waves (figure~\ref{fig:8}) for B and C,
comparing $H_{\tanh}$ (solid curves) with the coupled two-field model at $r_0=10$, $m_r=10b$ (circles). Both curvature peaks lie below the PBH limit for $\Delta=0.3$~\cite{Gow:2020bzo}.}
\label{fig:8}
\end{figure}

In figures~\ref{fig:7} and~\ref{fig:8}, the two-field curvature and induced gravitational-wave peaks agree
with the single-field $H_{\tanh}(t)$ calculation to better than $0.03\%$ (scalar) and $0.06\%$ (gravitational
waves) in both benchmarks B and C. As long as the orthogonal field is much heavier than
the feature rate ($m_r\gg b$) and $|\dot\theta|\ll m_r$, the single-field reduction from $H(t)$ alone is accurate for both the
curvature peak and the induced gravitational-wave signal.

\subsection{Two stages of inflation driven by different fields}
\label{app:stages}

What changes when the second field is light enough to drive a subsequent stage of inflation?
We test the two-stage model of Wang, Zhang, and Sasaki~\cite{Wang:2024vfv} (see also~\cite{Pi:2019ihn,Polarski:1992dq,Braglia:TwoField}):
\begin{align}
 S&=\int d^4x\sqrt{-g}\left[\frac R2-\frac{(\partial\phi)^2}{2}
 -\frac{(\partial\chi)^2}{2F}-U\right],\qquad
 F=e^{d\phi},\quad d=\sqrt{2/3},\label{e:A.11}\\
 U&=\frac{3M_\phi^2}{4}\left[1-\frac{1-\xi(\chi-\chi_0)^2}{F}\right]^2
 +\frac{\lambda}{4F^2}\left(\chi^2-\frac{m^2}{\lambda}\right)^2,\label{e:A.12}
\end{align}
using the parameter sets for cases 1 and 3 of~\cite{Wang:2024vfv} in~\eqref{e:A.11} and~\eqref{e:A.12} (with $\lambda=A\xi m^2$ and $\xi=5/16$, $A=2,1.6$ and $\chi_0/M_\phi=0.275/\sqrt{2\pi^2},0.145/\sqrt{2\pi^2}$, respectively). Defining
the total field speed $\dot\sigma^2=\dot\phi^2+\dot\chi^2/F$, the background obeys
\begin{equation}\label{e:A.13}
 \ddot\phi+3H\dot\phi+\frac{d}{2F}\dot\chi^2+U_{,\phi}=0,\qquad
 \ddot\chi+(3H-d\dot\phi)\dot\chi+FU_{,\chi}=0,
\end{equation}
with $3H^2=U+\tfrac12\dot\sigma^2$ and $-2\dot H=\dot\sigma^2$. Initially, the scalaron $\phi$ in~\eqref{e:A.13} drives the first stage of inflation
and oscillates around its minimum, producing a Hubble drop (whose fitted rate $b/H_0<1$ lies
outside the sharp limit of section~\ref{sec:analytic}) while $\chi$ remains nearly frozen; eventually $\chi$ takes over
and drives the second stage (figure~\ref{fig:9}).

\begin{figure}[!htb]
\centering
\includegraphics[width=.94\linewidth,keepaspectratio]{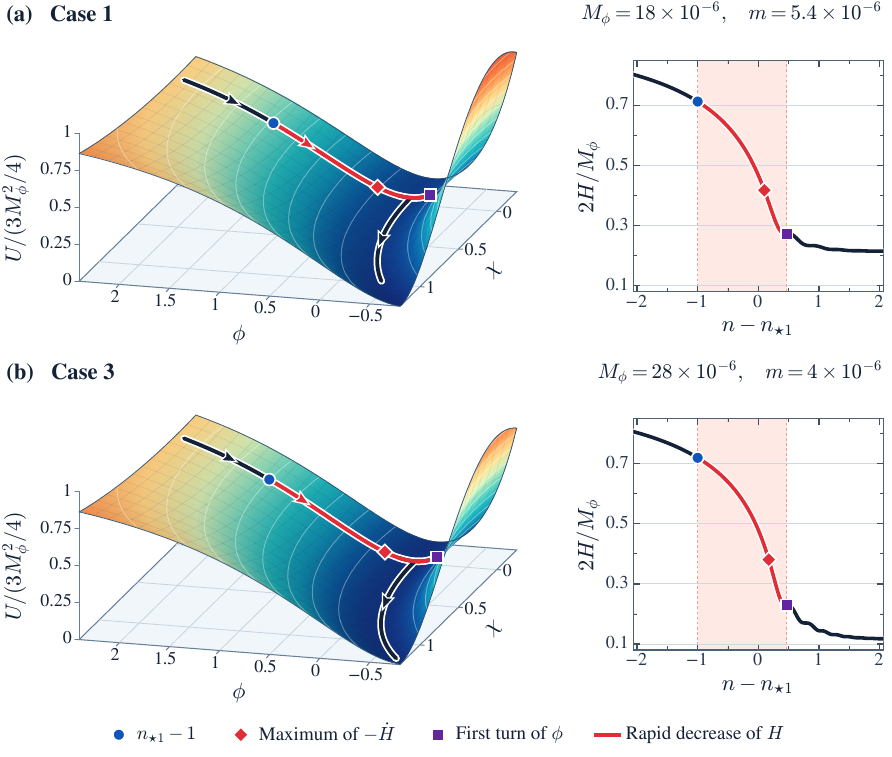}
\caption{Potential $U/(3M_\phi^2/4)$ and $2H/M_\phi$ versus $n-n_{*1}$ ($n=\ln a$) for cases 1 and 3. Here $n_{*1}$ marks the first upward crossing of $\epsilon=1$. During
the drop, $\chi$ remains tiny ($\sim10^{-6}$) and moves toward large values only in the second stage.}
\label{fig:9}
\end{figure}

With the curved field-space metric $G_{IJ}={\rm diag}(1,F^{-1})$ for $\varphi^I=(\phi,\chi)$ and covariant derivative
$D_t Q^I=\dot Q^I+\Gamma^I{}_{JK}\dot\varphi^J Q^K$, the flat-slice perturbations satisfy~\cite{Langlois:2008wt,Achucarro:2010da,Gong:MultiField}
\begin{equation}\label{e:A.16}
 \begin{gathered}
 D_t^2 Q^I+3H D_t Q^I+
 \left(\frac{k^2}{a^2}\delta^I{}_J+\mathcal M^I{}_J\right)Q^J=0,\\
 \mathcal M^I{}_J=G^{IK}\nabla_K\nabla_J U
 +\frac{\dot\varphi^I\dot\varphi_J-\dot\sigma^2\delta^I{}_J}{6}
 -\frac{1}{a^3}D_t\left(\frac{a^3}{H}\dot\varphi^I\dot\varphi_J\right),
 \end{gathered}
\end{equation}
initialised deep inside the horizon as two independent vacuum modes ($\alpha=1,2$) for $Q^\phi$ and
$Q^\chi/\sqrt F$. At the end of inflation, the total curvature perturbation is obtained by projecting
onto the background velocity:
\begin{equation}\label{e:A.18}
 \zeta_k^{(\alpha)}=-H\frac{\dot\phi Q_k^{\phi(\alpha)}
 +\dot\chi Q_k^{\chi(\alpha)}/F}{\dot\sigma^2},\qquad
 \Pz(k)=\frac{k^3}{2\pi^2}\sum_{\alpha=1}^2|\zeta_k^{(\alpha)}|^2.
\end{equation}
For the single-field comparison, we evolve the single-field equation using the exact $a(t)$ together
with the cycle-averaged slow-roll parameter $\langle\epsilon\rangle=-\Delta\ln H/\Delta\ln a$ between successive
maxima of $\dot\phi^2/(2H^2)$; this preserves the Hubble drop while avoiding spurious singularities at small kinetic minima.

During the Hubble drop, the light field $\chi$ carries a negligible fraction of the cycle-averaged
kinetic energy, so $H(t)$ is controlled by the oscillating scalaron $\phi$, whereas fluctuations in $\chi$
act as an almost pure inflationary isocurvature perturbation. Once $\phi$ settles into its minimum
and $\chi$ drives the second stage, these isocurvature fluctuations perturb the duration of
the second stage and convert into the adiabatic curvature perturbation, $\zeta_k\simeq-HQ^\chi_k/\dot\chi$. By
integrating the coupled system~\eqref{e:A.16} through to the end of inflation, this converted isocurvature
contribution is completely absorbed into the final adiabatic power spectrum $\Pz(k)$
in eq.~\eqref{e:A.18} and accounts for virtually the entire peak. Because the heavy scalaron $\phi$ has
settled by the end of the second stage, inflation finishes along an effectively single-field trajectory
in $\chi$. We assume that no post-inflationary isocurvature mode survives. Consequently, the
radiation-era induced gravitational-wave spectrum is again computed by inserting only this
final adiabatic spectrum $\Pz(k)$ into the adiabatic kernel~\eqref{e:A.10}, with no separate radiation-era
isocurvature source term.

\begin{figure}[!htb]\centering
\refstepcounter{figure}\label{fig:10}
\includegraphics[width=.95\linewidth,keepaspectratio]{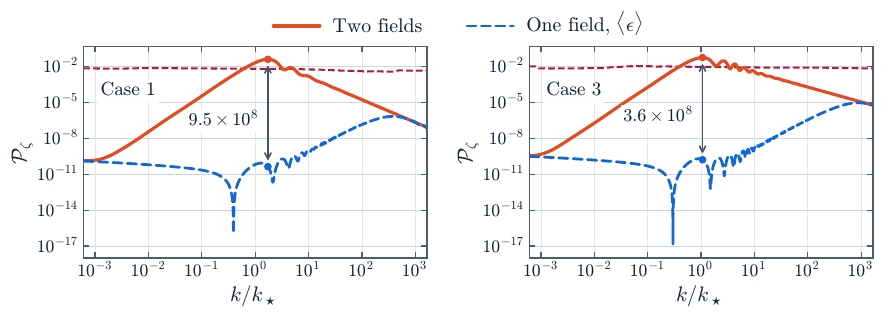}
\par\medskip
\includegraphics[width=.95\linewidth,keepaspectratio]{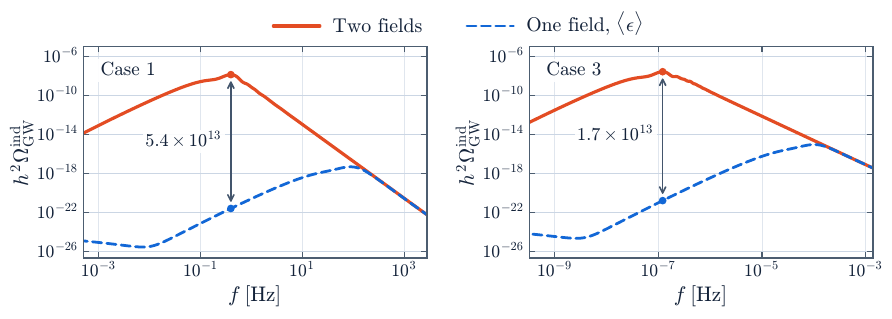}
\renewcommand{\figurename}{Figures~\ref*{fig:10} and}
\caption{Curvature spectra (figure~\ref{fig:10}) and induced gravitational waves today (figure~\ref{fig:11})
for cases 1 and 3, showing the eight-order-of-magnitude (scalar) and thirteen-order-of-magnitude (GW) gap between the two-field calculation (solid) and the single-field reduction
using $\langle\epsilon\rangle$ (dashed) at the respective two-field peaks. The upper axes use $k_\star=a(n_{*1})H(n_{*1})$. The horizontal dashed lines in figure~\ref{fig:10} show the PBH limit for $\Delta=0.3$~\cite{Gow:2020bzo} at the scales of cases 1 and 3~\cite{Wang:2024vfv}. Both two-field peaks exceed this guide. An exclusion would require a calculation for their actual shapes.}
\label{fig:11}
\end{figure}

In figures~\ref{fig:10} and~\ref{fig:11}, the two-field curvature peak reaches $\Pz^{\rm peak}=0.0419$ and $0.0591$ in cases 1 and 3, whereas the
single-field reduction using $\langle\epsilon\rangle$ gives $4.40\times10^{-11}$ and $1.66\times10^{-10}$ at the same wavenumbers---an underestimate by more than
eight orders of magnitude---resulting in a gap of more than thirteen orders of magnitude in
the induced gravitational-wave signal at the two-field peak frequencies ($1.28\times10^{-8}$ and $2.56\times10^{-8}$ versus $2.37\times10^{-22}$ and $1.51\times10^{-21}$, respectively). Even resolving the rapid
oscillations of $\phi$ in $H(t)$ cannot repair this mismatch, because $H(t)$ fixes only the total kinetic
energy $\dot\sigma^2$ and carries no information about the independent isocurvature fluctuations of
$\chi$. Thus, while $H(t)$ determines the primary tensor spectrum via~\eqref{e:A.1} without the EFT operator, in these examples it reproduces the scalar-induced gravitational waves only if the field
that governs $H(t)$ also carries $\zeta$.

\par\endgroup

\FloatBarrier

{
\section{The effect of expansion on the curvature spectrum}\label{app:gbpeak}

\subsection{The two wings}\label{app:gbwings}

Is the sharp-drop condition $b\gg H_0$ enough to neglect cosmic expansion during the transition? Although the Hubble rate $H(t)$ completes most of its drop over a time of order $1/b$, its time derivative $|\dot H|$---and hence the slow-roll parameter $\epsilon=-\dot H/H^2$---remains much larger than its background value long after $H$ is already close to $H_1$. From section~\ref{sec:amplification}, in the shifted time variable $x=bt-\tfrac12\ln(H_0/H_1)$, the profile of $\epsilon$ behaves at large $|x|$ as
\begin{equation}\label{eq:wing-profile}
 \epsilon(x)=\eb+\emx\sech^2 x
 \simeq \eb\left(1+e^{L-2|x|}\right),\qquad |x|\gg1,
\end{equation}
where $L\equiv\ln(4\emx/\eb)$.

For $L\gg1$, the feature term in~\eqref{eq:wing-profile} drops to the size of the slow-roll background ($\epsilon\simeq2\eb$) near $x\simeq-L/2$ and $x\simeq+L/2$. We call the regions around these two points the first and second wings of the drop. Because the two wings are separated by a cosmic time $\Delta t=L/b$, neglecting expansion across the entire feature requires the stricter condition $H_0L/b\ll1$. Over this interval, the physical momentum $k/a$ of a mode redshifts by the factor $a(L/2)/a(-L/2)$ (writing $a$ as a function of $x$). In benchmark C, this factor is $5.8$: the peak mode $k/(a_cb)=0.385$ enters the first wing well inside the horizon ($k/(aH)=5.6$), yet is already crossing the horizon on the second wing ($k/(aH)=0.97$), as shown in figure~\ref{fig:two-wings}.

\begin{figure}[!htb]
\centering
\includegraphics[width=.90\linewidth,keepaspectratio]{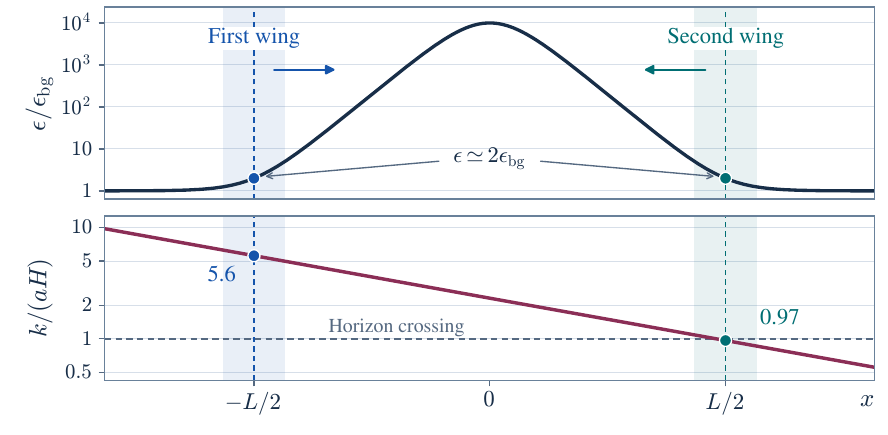}
\caption{The two wings for benchmark C. The dots in the upper
panel mark the points where $\epsilon\simeq2\eb$. The arrows indicate
the directions in which we integrate the two solutions of the mode equation.
The lower panel shows the mode at the maximum of $\Pz$, $k/(a_cb)=0.385$.
It is well inside the horizon on the first wing and crosses it on the second.}
\label{fig:two-wings}
\end{figure}

\subsection{The power spectrum at \texorpdfstring{$c=0$}{c=0}}\label{app:expanding}

We now derive the curvature spectrum~\eqref{e:expanding} and the Bogolyubov coefficient $\beta_k$ for arbitrary $H_0L/b$ with the EFT operator switched off ($c=0$). The idea is to split the drop into three regions---the two slow-roll wings ($x\simeq\mp L/2$), the intermediate exponential slopes ($1\ll|x|\ll L/2$), and the central peak of $\epsilon$ ($|x|\lesssim1$)---and match an incoming mode $u$ to a decaying post-drop mode $v$ through their conserved Wronskian at $x=0$ (see~\cite{Yokoyama:Wronskian} for the Wronskian method).

Neglecting the slow-roll drift of $H$, integrating eq.~\eqref{e:1.1} with $a=a_c$ at $t=0$ gives the scale factor, while the $c=0$ scalar mode equation~\eqref{e:4.2} in terms of $x$ and $Z^2\equiv\epsilon/\eb$ becomes
\begin{equation}\label{eq:wingmodeB}
 \frac{a}{a_c}=\frac{e^{(H_0+H_1)t/2}}{(\cosh bt)^{(H_0-H_1)/(2b)}},
 \qquad (a^3 Z^2 u')'+\frac{k^2}{b^2}\,a Z^2 u=0,
\end{equation}
where $bt=x+\tfrac12\ln(H_0/H_1)$ and primes denote $d/dx$. We normalise the incoming mode $u$ to its late-time value in the absence of the drop, so that the final curvature spectrum is simply $\Pz(k)=\Pz^{(0)}|u(\infty)|^2$.

To pick out the constant late-time amplitude $u(\infty)$ after horizon exit, we introduce a second solution $v$ that decays at late times. On their respective slow-roll branches, the two modes take the standard de Sitter forms
\begin{equation}\label{e:wingwaves}
 u=\left(1-\frac{ik}{aH_0}\right)e^{ik/(aH_0)}\quad(x<-L/2),\qquad
 v=\sin\frac{k}{aH_1}-\frac{k}{aH_1}\cos\frac{k}{aH_1}\quad(x>L/2).
\end{equation}
By eq.~\eqref{eq:wingmodeB}, the rescaled Wronskian $W\equiv(a/a_c)^3 Z^2(uv'-u'v)$ is independent of $x$. We evaluate $W$ at two points:
\begin{enumerate}
\item At late times ($x\to+\infty$), $Z^2\to1$, $u\to u(\infty)$ with $u'\to0$, and $v\simeq\tfrac13(k/(aH_1))^3$ as $k/(aH_1)\to0$. Using $a'/a=H_1/b$ gives $v'\simeq-k^3/(bH_1^2a^3)$, so $W=-q^3(b/H_1)^2u(\infty)$, where $q\equiv k/(a_cb)$.

\item At the centre ($x=0$), we integrate the mode equation for $f=u,v$ $((a/a_c)^3 Z^2 f')'=-q^2(a/a_c)Z^2 f$ forward from the left for $u$ and backward from the right for $v$. Because the two integrations run in opposite directions, their contributions enter $u'(0)$ and $v'(0)$ with opposite signs and therefore add in $uv'-u'v$. Since $Z^2\simeq(\emx/\eb)\sech^2 x$ peaks sharply in $|x|\lesssim1$, where $u$ and $v$ vary slowly, we may pull $u(0)$ and $v(0)$ outside the integral to leading order in $q^2$.
\end{enumerate}

Extending the central integral to $(-\infty,\infty)$ and keeping the dominant piece enhanced by $\emx/\eb$, equating $W(\infty)=W(0)$ gives
\begin{equation}\label{e:wingprojection}
 -q^3\left(\frac{b}{H_1}\right)^2 u(\infty)\simeq q^2\frac{\emx}{\eb}
 u(0)v(0)\int_{-\infty}^{\infty} \frac{a}{a_c}\sech^2x\,dx.
\end{equation}

Next, we propagate $u$ and $v$ from the wings ($x=\mp L/2$) to the centre ($x=0$). Along the intermediate slopes $1\ll|x|\ll L/2$, we have $Z^2\simeq e^{L-2|x|}$, while the expansion rate is nearly constant: $a'/a\simeq H_0/b$ for $x<0$ and $a'/a\simeq H_1/b$ for $x>0$. To second order in $k/(ab)$, the slowly varying solutions of eq.~\eqref{eq:wingmodeB} obey
\begin{equation}\label{eq:wingslopesB}
 \frac{u'}{u}\simeq-\frac{k^2}{a^2 b(2b+H_0)}\quad(x<0),\qquad
 \frac{v'}{v}\simeq \frac{k^2}{a^2 b(2b-H_1)}\quad(x>0),
\end{equation}
which can be verified directly by substitution using $(a^{-2})'=-2(H/b)a^{-2}$. Integrating $u'/u$ from $-L/2$ to $0$ and $v'/v$ from $L/2$ to $0$ produces an exponential damping factor whose exponent gives the first two terms of $D$ in eq.~\eqref{e:wingD}.

Finally, we include the finite width of the transition across each wing. Near the first wing ($x\simeq-L/2$), $Z^2\simeq1+e^{2x+L}$. Integrating eq.~\eqref{eq:wingmodeB} once across this region to second order in $k/[b\,a(-L/2)]$ and $H_0/b$ gives
\begin{equation}\label{eq:wing-correction}
 u'(x)\simeq\frac{u'(-L/2)+(x+L/2)u''(-L/2)
 -\dfrac{k^2 u(-L/2)}{2b^2 a^2(-L/2)}e^{2x+L}}{1+e^{2x+L}},
\end{equation}
where $u(-L/2)$ and its derivatives on the right-hand side are extrapolated from the slow-roll mode~\eqref{e:wingwaves}. For an abrupt transition at $x=-L/2$, the smooth factor $(1+e^{2x+L})^{-1}$ in~\eqref{eq:wing-correction} would be replaced by the step function $\Theta(-L/2-x)$. Setting $\xi=x+L/2$, the difference $(1+e^{2\xi})^{-1}-\Theta(-\xi)$ is odd in $\xi$: its integral vanishes---leaving the constant $u'(-L/2)$ and $e^{2\xi}$ terms unchanged---while its first moment equals $\pi^2/24$ (see the Fermi--Dirac integral in the NIST DLMF, \href{https://dlmf.nist.gov/25.12.E14}{eq.~(25.12.14)}). Integrating $u'(x)$ across the wing therefore adds a smoothness correction $+\frac{\pi^2}{24}u''(-L/2)$ to the matched value of $u(-L/2)$. On the second wing ($x\simeq L/2$), both the step orientation and the integration direction flip, so the two minus signs cancel and yield the same-sign correction $+\frac{\pi^2}{24}v''(L/2)$.

Differentiating eq.~\eqref{e:wingwaves} twice gives the exact identities
\begin{equation}\label{eq:wing-second}
\begin{aligned}
 u''(-L/2)&=\left[\frac{k^2}{a^2b^2}\left(3e^{ik/(aH_0)}-u\right)\right]_{x=-L/2},\\
 v''(L/2)&=\left[\frac{k^2}{a^2b^2}\left(3\sin\frac{k}{aH_1}-v\right)\right]_{x=L/2}.
\end{aligned}
\end{equation}
Adding $\frac{\pi^2}{24}u''(-L/2)$ to $u(-L/2)$ and $\frac{\pi^2}{24}v''(L/2)$ to $v(L/2)$ using~\eqref{eq:wing-second} splits cleanly into two pieces: the first terms shift the prefactors by $\frac{\pi^2 k^2}{8a^2b^2}$ on each wing, while the $-u$ and $-v$ terms give factors of $1-\frac{\pi^2 k^2}{24a^2b^2}$. Rewriting the latter as exponentials (as in eq.~\eqref{e:5.7}) yields the final term of $D$ in eq.~\eqref{e:wingD}. Combining this wing matching with the interior propagation~\eqref{eq:wingslopesB} gives
\begin{equation}\label{eq:wingproductB}
\begin{aligned}
 u(0)v(0)\simeq{}&e^{-D}\left[e^{ik/(aH_0)}
 \left(1+\frac{\pi^2 k^2}{8a^2b^2}-\frac{ik}{aH_0}\right)\right]_{x=-L/2}\\
 &\times\left[\left(1+\frac{\pi^2 k^2}{8a^2b^2}\right)\sin\frac{k}{aH_1}
 -\frac{k}{aH_1}\cos\frac{k}{aH_1}\right]_{x=L/2}.
\end{aligned}
\end{equation}
Inserting eq.~\eqref{eq:wingproductB} into eq.~\eqref{e:wingprojection} yields the curvature power spectrum~\eqref{e:expanding}. As a check, in the flat-space, sub-horizon limit ($H_0L/b\ll1$ and $k/a\gg H$ on both wings), the scale factor remains close to $a_c$, the integral in eq.~\eqref{e:wingprojection} approaches $2$, and $2D\to(L+\pi^2/6)q^2$; maximising over the oscillation phase then reproduces the fixed-$a_c$ envelope~\eqref{e:5.9}.

To obtain the Bogolyubov coefficient $\beta_k$ needed for the back-reaction integral~\eqref{eq:wingenergy}, we repeat the same Wronskian calculation choosing $v$ to be the post-drop positive-frequency mode, $v=\bigl(1-\frac{ik}{aH_1}\bigr)e^{ik/(aH_1)}$ for $x>L/2$. In the conventions of eqs.~\eqref{e:3.7} and~\eqref{e:4.5}, $u=(H_1/H_0)(\alpha_k v+\beta_k v^*)$ on the post-drop branch, so the left-hand side of eq.~\eqref{e:wingprojection} becomes $-2i q^3 b^2\beta_k/(H_0H_1)$. Propagating this $v$ from $x=L/2$ to $x=0$ by the same steps gives
\begin{equation}\label{eq:wingbeta}
\begin{aligned}
 \beta_k\simeq{}&\frac{i H_0 H_1}{2 q b^2}\frac{\emx}{\eb}\,e^{-D}
 \left(\int_{-\infty}^{\infty}\frac{a}{a_c}\sech^2 x\,dx\right)\\
 &\times\left[e^{ik/(aH_0)}\left(1+\frac{\pi^2 k^2}{8a^2 b^2}-\frac{ik}{aH_0}\right)\right]_{x=-L/2}\\
 &\times\left[e^{ik/(aH_1)}\left(1+\frac{\pi^2 k^2}{8a^2 b^2}-\frac{ik}{aH_1}\right)\right]_{x=L/2}.
\end{aligned}
\end{equation}

\subsection{The leading correction from the EFT operator}\label{app:gbfinite}\label{app:gbheight}

We now include the Gauss--Bonnet EFT operator at first order in $sc$ and derive the leading correction~\eqref{e:5.16} to the induced gravitational-wave peak. To compare spectra with and without the EFT operator at the same pre-feature amplitude $\Pz^{(0)}$, we hold the initial scalar kinetic coefficient fixed at $Q(H_0)=\eb$. On either slow-roll branch, where $\dot\epsilon$ is negligible and $\epsilon_b\equiv-\dot H/H^2$ is constant, the quadratic action~\eqref{e:4.1} gives, to first order in $sc$,
\begin{equation}\label{e:B.1}
 Q(H)=\epsilon_b+sc\,\frac{H^2}{b\sqrt{H_0H_1}}\,\eb(1+\eb),
 \qquad Q(H_0)=\eb.
\end{equation}

This relation highlights two expansion-dependent effects discussed in section~\ref{sec:eft-peak}. First, since $H_0-H_1=2\emx H_0H_1/b$, the $H^2$ term in~\eqref{e:B.1} shifts the slow-roll normalisation $Q$ between the two branches by a relative amount of order $sc\,\emx(H_0/b)^2$. Second, across the feature itself, the leading EFT correction in~\eqref{e:4.3} is proportional to $\dot\epsilon$, which is odd in time and therefore has opposite signs on the two wings. At fixed scale factor $a$, the two wings cancel in the amplification amplitude and change only the oscillation phase at first order in $sc$. Cosmic expansion breaks this cancellation because a mode arrives at the second wing with both a smaller physical momentum and a smaller vacuum amplitude than on the first, leaving the net $O(sc\,H_0/b)$ shift quoted in eq.~\eqref{e:5.16}.

To derive eq.~\eqref{e:5.16}, we work in the regime $L\gg1$, $H_0L/b\ll1$, and $Lq^2\sim1$, holding $\Pz^{(0)}$ and $\emx$ fixed. Let $g\equiv sc$, and denote the physical momenta at the two wings (in units of $b$) by $q_\pm\equiv k/[b\,a(\pm L/2)]$.

On the first wing, we introduce the local coordinate $y=x+L/2$ (with primes now denoting $d/dy$), so that $Z^2\equiv\epsilon/\eb\simeq1+e^{2y}$. Keeping the leading derivative term in eq.~\eqref{e:4.3} gives $Q/\eb\simeq Z^2-gZ'$. The remaining $O(gH_0/b)$ non-derivative terms in $Q/\eb$ act on a mode that is constant at zeroth order in $q_-$ and $H_0/b$, so their effect on its amplitude is subleading.

We normalise the incoming slow-roll solution so that its extrapolation to $y=0$ equals $1$. On the outer side of the wing ($y\to-\infty$), it behaves as $(1-H_0 y/b)e^{-iq_-y}$, where the prefactor $1-H_0 y/b$ tracks the $a^{-1}$ redshifting of the vacuum amplitude. Integrating the mode equation~\eqref{e:4.2} once across the wing---setting $\zeta_k\simeq1$ inside the $q_-^2$ term---gives
\begin{equation}\label{eq:wing-first-order}
 \zeta_k'\simeq-\frac{iq_-+H_0/b+q_-^2\left[y+e^{2y}/2-g(Z-1)\right]}{Z^2-gZ'}.
\end{equation}
Here $y+e^{2y}/2-g(Z-1)$ in~\eqref{eq:wing-first-order} is the antiderivative of $Q/\eb$ chosen to approach $y$ as $y\to-\infty$ (where $Z\to1$). Notice how the imaginary and real parts behave:
\begin{itemize}
 \item At $g=0$, the imaginary term $-iq_-/Z^2$ integrates to $-iq_-(y-\ln Z)$, which vanishes on the inner side ($y\to+\infty$). Its $O(gq_-)$ correction therefore affects only the phase of the mode, not its amplitude.

 \item For the real part, let $C$ be the amplitude of the slowly varying solution on the inner side, matching eq.~\eqref{e:5.3} at $g=0$. Differentiating $\ln|C|$ with respect to $g$ at $g=0$ and integrating by parts using $Z'=Z-1/Z$ yields
 \begin{equation}\label{eq:wing-response}
  \left.\partial_g\ln|C|\right|_{g=0}
  \simeq-\frac{H_0}{b}\int_1^\infty\frac{dZ}{Z^4}
       +\frac{2q_-^2}{3}\int_1^\infty\frac{dZ}{Z(Z+1)}
  =-\frac{H_0}{3b}+\frac{2\ln2}{3}\,q_-^2,
 \end{equation}
 where the boundary term vanishes because $(y+e^{2y}/2)/Z^3-y+\ln Z\to0$ at both ends.
\end{itemize}

On the second wing, we integrate backward toward the centre using $y=L/2-x$. Two signs flip: the kinetic coefficient becomes $Q/\eb\simeq Z^2+gZ'$, and moving backward in time makes the vacuum amplitude grow as $1+H_1 y/b$. These two sign changes cancel in the first term of~\eqref{eq:wing-response}---leaving $-H_0/(3b)$ unchanged to leading order---while the second term reverses sign to $-(2\ln2/3)\,q_+^2$.

As shown in appendix~\ref{app:expanding}, the two wing amplitudes multiply in the Wronskian that determines $\beta_k$. Since $\ln[a(L/2)/a(-L/2)]\simeq H_0L/b$, the squared momenta on the two wings differ by $q_-^2-q_+^2\simeq2q^2H_0L/b$. Adding the two wing contributions gives
\begin{equation}\label{eq:beta-response}
 \left.\partial_g\ln|\beta_k|\right|_{g=0}\simeq
 \frac{2H_0}{3b}\left(2Lq^2\ln2-1\right).
\end{equation}

To translate this into the shift of the induced gravitational-wave peak, recall that for $|\beta_k|\gg1$ the phase-averaged curvature spectrum~\eqref{e:5.8} scales as $\overline{\mathcal P}_\zeta\propto|\beta_k|^2$. At $g=0$ and leading order in $1/L$, eq.~\eqref{e:5.9} gives $\overline{\mathcal P}_\zeta\propto q^2e^{-Lq^2}$, which obeys $\frac{d}{d\ln k}\overline{\mathcal P}_\zeta=(2-2Lq^2)\overline{\mathcal P}_\zeta$. Eliminating $2Lq^2$ in favour of $2-d/d\ln k$ in~\eqref{eq:beta-response} yields
\begin{equation}\label{eq:scalar-response}
 \left.\partial_g\overline{\mathcal P}_\zeta\right|_{g=0}
 \simeq\frac{4H_0}{3b}\left(2\ln2-1-\ln2\,\frac{d}{d\ln k}\right)
 \left.\overline{\mathcal P}_\zeta\right|_{g=0}.
\end{equation}
In the induced gravitational-wave integral~\eqref{e:4.7}, $\overline{\mathcal P}_\zeta$ enters quadratically (as $\overline{\mathcal P}_\zeta(ku)\overline{\mathcal P}_\zeta(kv)$). The constant piece of~\eqref{eq:scalar-response} therefore contributes twice, while the two logarithmic derivatives combine into a single derivative $d/d\ln k$ acting on the induced spectrum, which vanishes at the unperturbed maximum. This gives eq.~\eqref{e:5.16}:
\begin{equation}\label{eq:induced-response}
 \frac{\overline{\Omega}_{\rm peak}(\Lambda)}{\overline{\Omega}_{\rm peak}(\infty)}-1
 \simeq\frac83(2\ln2-1)\,sc\,\frac{H_0}{b}.
\end{equation}
\par}

\FloatBarrier
{\setlength{\baselineskip}{16.15pt}

\providecommand{\href}[2]{#2}\begingroup\raggedright\endgroup

}
\end{document}